\documentclass[a4paper,11pt]{article}
\pdfoutput=1
\input{glyphtounicode}
\usepackage[T1]{fontenc}
\usepackage{lmodern}
\usepackage[margin=1.05in,includefoot]{geometry}
\usepackage{amsmath,amssymb,amsthm,mathtools}
\usepackage[hidelinks]{hyperref}
\usepackage[protrusion=false]{microtype}
\usepackage{tikz}
\IfFileExists{accsupp.sty}{\usepackage{accsupp}}{}
\newcommand{\BeginRectangleFigure}[1]{%
  \def\RectangleFigureDescription{#1}%
  \ifdefined\BeginAccSupp
    \pdfliteral direct{/Figure << /Alt (\pdfescapestring{#1}) >> BDC}%
  \else
    \par\noindent #1\par
  \fi}
\newcommand{\EndRectangleFigure}{\ifdefined\BeginAccSupp\pdfliteral direct{EMC}\fi}
\DeclareRobustCommand{\RectangleCaptionPeriod}{%
  \ifdefined\BeginAccSupp
    \BeginAccSupp{method=escape,ActualText={. \RectangleFigureDescription}}.%
    \EndAccSupp{}%
  \else .\fi}
\hypersetup{pdftitle={Self-Testing n\textminus{}1 Bell Pairs with a 2\texttimes{}n Magic Rectangle},pdfauthor={Isaac Barouch Essayag; Aryeh Lev Zabokritskiy (Yohananov)},pdflang={en-US}}
\newtheorem{theorem}{Theorem}[section]
\newtheorem{lemma}[theorem]{Lemma}
\newtheorem{proposition}[theorem]{Proposition}
\newtheorem{corollary}[theorem]{Corollary}
\theoremstyle{remark}\newtheorem{remark}[theorem]{Remark}
\newcommand{\Id}{I}
\newcommand{\Tr}{\operatorname{Tr}}
\newcommand{\supp}{\operatorname{supp}}
\newcommand{\ket}[1]{\lvert #1\rangle}
\newcommand{\bra}[1]{\langle #1\rvert}
\newcommand{\ac}[2]{\{#1,#2\}}
\newcommand{\cE}{\mathcal E}
\newcommand{\cO}{\mathcal O}
\newcommand{\Tp}{\mathsf T}
\title{Self-Testing $n-1$ Bell Pairs\\\smash[b]{with a $2\times n$ Magic Rectangle}}
\newcommand{\RectangleAuthors}{\begin{minipage}{0.88\textwidth}
\centering
\normalsize Isaac Barouch Essayag\par
\vspace{6pt}
\small MIGAL--Galilee Research Institute, Kiryat Shmona, Israel;\par
and Tel-Hai University of Kiryat Shmona in the Galilee,\par
Kiryat Shmona, Israel\par
\vspace{4pt}
{\hypersetup{hidelinks}\href{mailto:isaac.es@migal.org.il}{\texttt{isaac.es@migal.org.il}}}\par
\vspace{18pt}
\normalsize Aryeh Lev Zabokritskiy (Yohananov)\par
\vspace{6pt}
\small Department of Computer Science, MIGAL--Galilee Research Institute,\par
Kiryat Shmona, Israel; and Department of Computer Science,\par
Tel-Hai University of Kiryat Shmona in the Galilee, Kiryat Shmona, Israel\par
\vspace{4pt}
{\hypersetup{hidelinks}\href{mailto:yuhanalev@telhai.ac.il}{\texttt{yuhanalev@telhai.ac.il}}}\par
\vspace{4pt}
ORCID: {\hypersetup{hidelinks}\href{https://orcid.org/0000-0003-3151-6192}{0000-0003-3151-6192}}
\end{minipage}}
\author{\RectangleAuthors}
\date{}
\begin{document}
\maketitle
\begin{abstract}
\leavevmode\pdfbookmark[1]{Abstract}{abstract}%
In a magic rectangle, the prescribed products of the signs in the rows and
columns multiply to $-1$. Two players fill a row and a column chosen
independently and uniformly, subject to these prescriptions, and win if
they agree at the intersection. For two rows and $n$ columns, we prove
Adamson and Wallden's conjecture that the almost-quantum value is
$p_n=(1+\sqrt{1-1/n})/2$. The finite-dimensional quantum and
commuting-operator values also equal $p_n$.
For $n\ge2$, attaining $p_n$ in finite dimensions self-tests $n-1$
Bell pairs and both players' measurements on the supports of their local
states, up to local isometries and ancillary systems.
Among quantum random access codes of arbitrary finite dimension that hide the
full parity of $n\ge2$ independent uniform input bits, the maximum probability
of recovering a uniformly chosen bit is also $p_n$. Up to an isometry, every
optimal encoding consists of the states of Suzuki's two bases, one for each
input parity, tensored with a common ancillary state.
\end{abstract}

\section{Introduction}
Attaining the optimal winning probability in a nonlocal game can determine the
shared state and both players' measurements. Magic rectangles extend the
magic square of Mermin and Peres \cite{Mermin,Peres}. In the form given by
Adamson and Wallden \cite[Sec.~3]{AW}, a referee sends Alice one row
and Bob one column of a table, independently and uniformly at random. Alice
fills her row with signs $\pm1$ whose product is a sign prescribed for that
row, Bob fills his column with signs whose product is prescribed for that
column, and the players win when they write the same sign in the cell where
the row and the column meet. The prescribed signs multiply to $-1$, so no
single filling of the table meets all the constraints. This paper concerns
tables with two rows and $n$ columns. For them the classical value is
$1-1/(2n)$ \cite[Eq.~(32)]{AW}.

Adamson and Wallden proved the lower bound $1-(2-\sqrt2)/(2n)$ for the quantum
value of these games with $n\ge2$ and computed upper bounds from level $1+AB$ of the
hierarchy of Navascu\'es, Pironio and Ac\'in \cite{NPA}, which for two
parties is the almost-quantum relaxation \cite{almostquantum}.
Their numerical values at level $1+AB$ for $2\le n\le6$ agree with the expression
$(1+\sqrt{1-1/n})/2$, and their Conjecture~17 asserts that this expression is
the value of the level $1+AB$ relaxation for every $n\ge1$
\cite[Theorem~13, Sec.~5.2.2, Table~2, Eq.~(34) and Conjecture~17]{AW}. The
conjecture thus concerns a relaxation, whose value bounds the quantum value
from above. For $n=2$ the game is the Clauser--Horne--Shimony--Holt (CHSH) game, with value $(2+\sqrt2)/4$
\cite[Theorem~15 and Corollary~16]{AW}. At the optimum, CHSH self-tests one
Bell pair and both players' measurements \cite{PR,MYS}.
The three-column game, the first case
beyond CHSH, has optimal winning probability $(1+\sqrt{2/3})/2$ for
finite-dimensional quantum strategies, for commuting-operator strategies and
in the relaxation, and its optimal finite-dimensional strategies have been
classified \cite[Theorem~2.1 and Corollary~3.3]{EZ}. Here we determine the game
value and classify the optimal finite-dimensional strategies for every $n\ge2$.

For every $n\ge2$ and every choice of prescribed signs with product $-1$,
the optimal winning probability of the $2\times n$ rectangle is
\[
p_n=\frac{1+\sqrt{1-1/n}}2
\]
in three models: for finite-dimensional quantum strategies with arbitrary
measurements, for commuting-operator strategies, and in the level $1+AB$
relaxation. All three models use the same legal row and column answers as the
relaxation in Adamson and Wallden's Conjecture~17 \cite[Secs.~3 and~5.2.2]{AW}.
Together with the case $n=1$, where direct inspection gives $1/2$, this proves
Conjecture~17 of Adamson and Wallden. In particular, the
quantum value coincides with the almost-quantum value, the possibility that
Adamson and Wallden considered the most likely \cite[Sec.~7.1]{AW}.

A strategy reaching $p_n$ is available: through remote preparation, the random
access codes of Suzuki \cite{Suzuki} yield the reference strategy on a
maximally entangled state of local dimension $2^{n-1}$, that is, on $n-1$ Bell
pairs. Alice measures in Suzuki's basis for her row, and Bob applies the
decoder for his column. This shows that $n-1$ Bell pairs suffice. To see that
they are necessary, one
has to start from an arbitrary optimal strategy and use equality in an upper
bound to determine its state and its measurements. We do this in finite
dimensions. Every finite-dimensional strategy that wins with probability
$p_n$, with arbitrary measurements and an arbitrary mixed shared state,
contains $n-1$ Bell pairs up to local isometries, decoupled from every system
held by an adversary. Alice has two row measurements, each with $2^{n-1}$
outcomes, and Bob has $n$ binary column measurements. On the supports of the
local reduced states, the same isometries identify these measurements with
those of the reference strategy tensored with the identity on each player's
ancillary system. Thus each additional column costs one more Bell pair at the
optimum.

This classification of the optimal strategies is an exact
self-test in the sense of Mayers and Yao \cite{MY}, whose premise is a family
of observed statistics; here the premise is a single number, the winning
probability. Adamson and Wallden certify $n$ Bell pairs in parallel with
rectangles of three rows, for $n\equiv3\pmod4$ with $n>3$ \cite{AWselftest}. Their $3\times n$ games are won
with certainty, already by strategies with two Bell pairs, and additional
check rounds force the $n$ pairs \cite[Sec.~1.2]{AWselftest}; their
self-test is robust, with error $O(n^{5/2}\sqrt\varepsilon)$ when the
observed correlations are within $\varepsilon$ of the ideal ones
\cite[Theorem~14]{AWselftest}.
In the two-row game, the winning probability alone,
at its exact optimum, forces $n-1$ pairs.

The same analysis has a coding interpretation. In a finite-dimensional quantum
strategy, Alice's two row measurements prepare two ensembles on Bob's side.
After the answers in the second row are multiplied coordinatewise by the
prescribed column signs, one ensemble is indexed by even strings and the other
by odd strings. Averaging either ensemble with the probabilities of Alice's
outcomes gives Bob's reduced state. In a quantum random access code, the
decoder tries to recover a requested bit from the encoding of an $n$-bit string
\cite{ANTV}. Here the input string and requested coordinate are independent and
uniform. The code hides the full input parity exactly when the uniform averages
of its encoding states over even and odd strings agree. The constraint allows a
code to reveal parities of smaller subsets. Each code that hides the full input
parity gives a rectangle strategy in which Bob uses the code's decoders and the
players win with the code's success probability, as for three bits in
\cite[Proposition~7.1]{EZ}.

For $n\ge2$, the optimal average success probability of these codes over all
finite dimensions is $p_n$. A single isometry takes the encoding states of any
optimal code to the states of Suzuki's two orthonormal bases, one basis for
each input parity, tensored with a common ancillary state. On the support of
the average
state, the same isometry identifies the decoders with Suzuki's decoders
tensored with the identity on the ancillary system. Suzuki's code attains $p_n$
on $n-1$ qubits \cite{Suzuki}. Tan and Jafar proved that $p_n$ is optimal
on $n-1$ qubits for general binary random access codes
\cite[Theorem~1 and Corollary~1]{TJ}. We observe that their inequality
\cite[Lemma~1]{TJ}, which builds on work of Lin and de Wolf \cite{LdW}, gives
the same upper bound in every finite dimension when the two parity averages
agree. For two bits this is the parity-oblivious coding problem, whose optimum
$p_2$ follows from \cite[Theorems~2 and~3, arXiv v1]{CKKS}. Singh, Sasmal,
Nautiyal and Pan also obtain this two-bit value and state a self-test
with a maximally mixed ancillary state
\cite[Eq.~(12), Theorem~1 and Eq.~(50)]{Singh}. Our classification allows
an arbitrary common ancillary state and covers every $n\ge2$, extending
the three-bit classification of
\cite[Theorem~7.2]{EZ}.

For codes on $n-1$ qubits that hide the full input parity, Roy and Pan obtain
$1/2+(n-2+\sqrt2)/(2n)$ from their construction and describe it as the optimal
success probability \cite[Sec.~VI, Eq.~(42), arXiv v1]{RP}. For each $n\ge3$,
Suzuki's code in the
same dimension hides the full input parity and exceeds this value. It is
therefore a counterexample to Roy and Pan's Eq.~(42) as an upper bound for all
such codes. For $n=3$ the same comparison is made in \cite[Sec.~7]{EZ}.

Our contributions, in the order of the paper, are the following.
\begin{itemize}
\item We determine the optimal winning probability $p_n$ of the two-row
rectangle with $n$ columns, for every $n\ge2$, for finite-dimensional
quantum strategies, for commuting-operator strategies and in the level
$1+AB$ relaxation; together with the elementary case $n=1$, this proves
Conjecture~17 of Adamson and Wallden.
\item We classify all finite-dimensional strategies that attain $p_n$: up to
local isometries and ancillary systems they consist of $n-1$ Bell pairs and the
measurements of the reference strategy on the supports of the local states, and
each of these supports has dimension divisible by $2^{n-1}$.
\item We classify the optimal finite-dimensional random access codes for $n$
bits that hide the full input parity. Their optimal average success probability
is $p_n$.
\end{itemize}
Section~\ref{sec:game} defines the game and its three models, presents a
strategy that attains $p_n$ and states the two main theorems.
Section~\ref{sec:sos} proves the upper bound in all three models.
Section~\ref{sec:rigidity} determines the optimal finite-dimensional
strategies, and Section~\ref{sec:codes} transfers this classification to
random access codes. Section~\ref{sec:conclusion} concludes with two open
problems.

\section{The rectangle game and the main theorems}\label{sec:game}
\begin{figure}[b]
\centering
\BeginRectangleFigure{A table with two rows and four columns. The second row and the third column are shaded, and their common cell is shaded darker. The prescribed row products r0 and r1 are written to the right of the rows, and the prescribed column products c1 to c4 below the columns.}%
\begin{tikzpicture}[scale=0.85]
\fill[black!12] (0,0) rectangle (4,1);
\fill[black!12] (2,0) rectangle (3,2);
\fill[black!35] (2,0) rectangle (3,1);
\draw (0,0) grid (4,2);
\node[left] at (-0.15,1.5) {row $0$};
\node[left] at (-0.15,0.5) {row $1$};
\node[right] at (4.15,1.5) {$r_0$};
\node[right] at (4.15,0.5) {$r_1$};
\foreach \j in {1,2,3,4} \node at (\j-0.5,-0.4) {$c_{\j}$};
\end{tikzpicture}%
\EndRectangleFigure
\caption{The $2\times4$ rectangle\RectangleCaptionPeriod{} Alice receives a row, here row~$1$, and
fills it with signs whose product is the prescribed sign $r_1$; Bob receives
a column, here column~$3$, and fills it with signs whose product is $c_3$.
They win if they write the same sign in the darker cell, where the row and
the column meet. Since $r_0r_1c_1c_2c_3c_4=-1$, no single filling of the
table satisfies all six constraints.}
\label{fig:rectangle}
\end{figure}
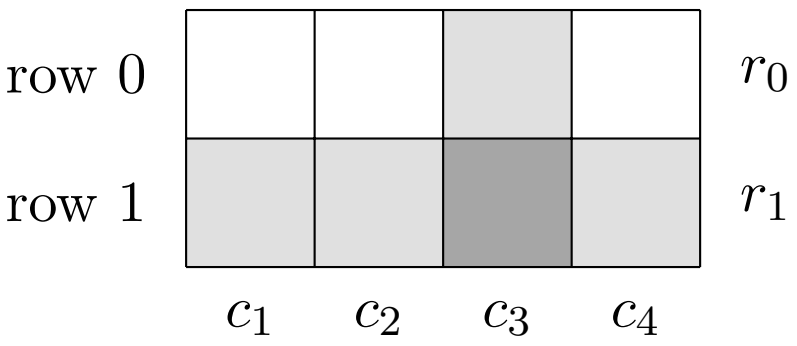

Fix $n\ge1$ and write $[n]\coloneqq\{1,\dots,n\}$. Following
\cite[Definition~1]{AW}, a $2\times n$ magic rectangle is specified by signs
$r_0,r_1,c_1,\dots,c_n\in\{\pm1\}$ with
\begin{equation}\label{eq:inconsistent}
r_0r_1c_1c_2\cdots c_n=-1 .
\end{equation}
A referee chooses a row $x\in\{0,1\}$ and a
column $j\in[n]$ independently and uniformly at random, and sends $x$ to
Alice and $j$ to Bob. Alice answers with a sign string $a\in\{\pm1\}^n$ for
her row whose entries have product $r_x$, and Bob answers with two signs
$(b_0,b_1)$ for his column whose product is $c_j$; these are the legal
answers. The players win if $a_j=b_x$, that is, if they agree in the cell
where the row and the column meet (Figure~\ref{fig:rectangle}). By
\eqref{eq:inconsistent} no single filling of the table satisfies all $n+2$
constraints. Adamson and Wallden call the sets of legal answers the natural
alphabets of the game and explain that it is the natural choice to exclude
answers violating the rules from the outcome sets altogether
\cite[Sec.~3, Eqs.~(7a)--(8)]{AW}. Their optimal winning probabilities, among
them the value of the level $1+AB$ relaxation in Conjecture~17, are defined
with these alphabets \cite[Sec.~3 and Corollary~6]{AW}. Here too the
measurements of the players have only the legal answers as outcomes, so the
level $1+AB$ relaxation considered below is the relaxation of that conjecture.

Adamson and Wallden show that all magic rectangle games of the same size are
equivalent, with the same optimal winning probability at every level of
correlations \cite[Lemma~5 and Corollary~6]{AW}; this paper uses the
following explicit normalization. Bob's legal answers in column $j$
are $(b,c_jb)$ with $b\in\{\pm1\}$, so his answer is determined by the sign
$b$ that he writes in row $0$. In row $1$, we replace each legal answer $a$
of Alice by the sign string $(c_1a_1,\dots,c_na_n)$ of coordinatewise
products. Alice then wins in row $1$ exactly when the $j$th entry $c_ja_j$
of the new string equals $b$, which is the same condition as $a_j=b$ in
row~$0$. The entries of the new string have product $r_1c_1\cdots c_n=-r_0$,
so the two rows now output strings of opposite parity; if $r_0=-1$, we
exchange the names of the two rows.
For $n=3$ with both rows even and all columns odd, as in \cite[Sec.~2]{EZ},
every $c_j$ equals $-1$, so the normalization is the negation of the second row.

We call a sign string $u\in\{\pm1\}^n$ even if $u_1\cdots u_n=1$ and odd
otherwise, and write $\cE$ and $\cO$ for the sets of even and odd strings;
each has $2^{n-1}$ elements. Throughout the paper the letters $s$ and $y$
denote even and odd strings, respectively. After the normalization, the game
reads as follows: on row $0$ Alice answers an even string $s\in\cE$, on
row~$1$ an odd string $y\in\cO$, Bob answers a sign $b$ for the column~$j$,
and the players win when Alice's string has the entry $b$ in position $j$.
The normalization relabels answers, and possibly rows, so it gives a
bijection between the strategies of the original game and those of the
normalized game that preserves the winning probability, in each of the models
below (in the relaxation the relabelling of outcome projectors permutes the
words indexing the rows and columns of a feasible moment matrix); through this
bijection, Theorems~\ref{thm:value} and
\ref{thm:rigidity}, which are stated for the normalized game, apply to every
$2\times n$ magic rectangle. The questions are
uniform, while the distribution of the answers is arbitrary; for
finite-dimensional strategies at the optimum, Alice's answers turn out to be
uniform (Lemma~\ref{lem:canonical}).

A finite-dimensional strategy consists of finite-dimensional Hilbert spaces
$\mathcal H_A$ and $\mathcal H_B$, a density operator $\rho_{AB}$ on
$\mathcal H_A\otimes\mathcal H_B$, positive operator-valued measures (POVMs)
$(M_{s|0})_{s\in\cE}$ and $(M_{y|1})_{y\in\cO}$ on $\mathcal H_A$ for the two
rows, and binary POVMs $(F_{+|j},F_{-|j})$ on $\mathcal H_B$ for the columns.
We allow any purification $\psi_{ABE}$ of $\rho_{AB}$; its purifying system
$E$ is held by an adversary, Eve. The winning probability is
\begin{equation}\label{eq:winprob}
p\coloneqq\frac1{2n}\sum_{j=1}^n\Bigl(\sum_{s\in\cE}\Tr\bigl[\rho_{AB}(M_{s|0}\otimes F_{s_j|j})\bigr]
+\sum_{y\in\cO}\Tr\bigl[\rho_{AB}(M_{y|1}\otimes F_{y_j|j})\bigr]\Bigr),
\end{equation}
and $\omega_Q(2,n)$ denotes its supremum over all finite-dimensional
strategies. A commuting-operator strategy consists of one Hilbert space, a
unit vector $\psi$, and POVMs for Alice and for Bob such that every effect of
Alice commutes with every effect of Bob; $\omega_{\mathrm{qc}}(2,n)$ denotes the supremum of the
corresponding winning probability. The third model is a semidefinite
relaxation. Level $1+AB$ of the hierarchy of Navascu\'es, Pironio and
Ac\'in \cite{NPA} replaces a strategy by a matrix $\Gamma$ indexed by the
words in the outcome projectors that contain at most one projector of each
player: the identity, a projector of Alice, a projector of Bob, or the
product of one of each. For a quantum strategy with state $\psi$, the entry
$\Gamma_{w_1,w_2}$ is the inner product of $w_1\psi$ and $w_2\psi$. A
feasible matrix is a positive semidefinite $\Gamma$ with
$\Gamma_{\Id,\Id}=1$ whose entries satisfy the linear constraints that
orthogonality and completeness of each measurement and commutation between
the players impose on such inner products; Appendix~\ref{app:npa} describes them.
The value $\omega_{1+AB}(2,n)$ is the supremum over feasible matrices of the
winning probability, which is a linear function of the entries. For two
players this relaxation is the almost-quantum set of correlations
\cite[Lemma~3 and Remark~1]{almostquantum}. A finite-dimensional strategy,
with its state purified, is a commuting-operator strategy, and a
commuting-operator strategy, made projective by Lemma~\ref{lem:dilation},
yields a feasible matrix with the same winning probability, so
\begin{equation}\label{eq:chain}
\omega_Q(2,n)\le\omega_{\mathrm{qc}}(2,n)\le\omega_{1+AB}(2,n).
\end{equation}

For projective measurements put
\begin{equation}\label{eq:observables}
D_j\coloneqq\sum_{s\in\cE}s_jM_{s|0},\qquad
C_j\coloneqq\sum_{y\in\cO}y_jM_{y|1},\qquad
B_j\coloneqq F_{+|j}-F_{-|j}.
\end{equation}
These are Hermitian reflections; the $D_j$ commute with one another, as do
the $C_j$, every operator of Alice commutes with every operator of Bob, and
\begin{equation}\label{eq:relations}
D_j^2=C_j^2=B_j^2=\Id,\qquad D_1D_2\cdots D_n=\Id,\qquad C_1C_2\cdots C_n=-\Id,
\end{equation}
because every outcome of row $0$ is even and every outcome of row $1$ is
odd. With
\begin{equation}\label{eq:bell}
X_j\coloneqq D_j+C_j,\qquad S\coloneqq\sum_{j=1}^nX_jB_j ,
\end{equation}
the winning probability \eqref{eq:winprob} and the bias $\beta\coloneqq2p-1$
are
\begin{equation}\label{eq:score}
p=\frac12+\frac{\langle S\rangle}{4n},\qquad \beta=\frac{\langle S\rangle}{2n}.
\end{equation}
Here $\langle\,\cdot\,\rangle$ denotes the expectation in the shared state, and
for a tensor-product strategy $X_jB_j$ stands for $X_j\otimes B_j$; for a feasible
matrix of the relaxation, $\langle S\rangle$ stands for the corresponding linear
combination of its entries (Appendix~\ref{app:npa}).
The normalization makes both rows contribute to $X_jB_j$ with the same sign.
We write
\[
\beta_n\coloneqq\sqrt{1-\frac1n},\qquad p_n\coloneqq\frac{1+\beta_n}2 ,
\]
so that $p\le p_n$ is equivalent to $\langle S\rangle\le2n\beta_n=2\sqrt{n(n-1)}$.
For $n=3$, \eqref{eq:score} is the expression $1/2+\langle S\rangle/12$ of
\cite[Sec.~2]{EZ}. For general POVMs the operators \eqref{eq:observables} are
Hermitian contractions and \eqref{eq:score} still holds;
Section~\ref{sec:rigidity} works in this generality, and
Lemma~\ref{lem:dilation} reduces commuting-operator strategies with POVMs to
projective ones.

\begin{figure}[t]
\centering
\BeginRectangleFigure{A cube whose eight vertices are the sign strings of length three. The four even strings are drawn as filled dots and the four odd strings as open dots; every edge joins an even and an odd string. Four edges are dashed: the two edges in the second coordinate direction between strings whose first entry is minus, the edge between plus minus plus and plus minus minus, and the edge between minus plus plus and minus plus minus. Every square face contains one or three dashed edges. A key beside the cube shows a solid line for the sign plus one and a dashed line for the sign minus one.}%
\begin{tikzpicture}[scale=1.0,every node/.style={font=\small}]
\coordinate (ppp) at (0,0);
\coordinate (mpp) at (2.6,0);
\coordinate (pmp) at (0,2.6);
\coordinate (mmp) at (2.6,2.6);
\coordinate (ppm) at (1.2,0.85);
\coordinate (mpm) at (3.8,0.85);
\coordinate (pmm) at (1.2,3.45);
\coordinate (mmm) at (3.8,3.45);
\draw (ppp)--(mpp); \draw (pmp)--(mmp); \draw (ppm)--(mpm); \draw (pmm)--(mmm);
\draw (ppp)--(pmp); \draw[dashed] (mpp)--(mmp); \draw (ppm)--(pmm); \draw[dashed] (mpm)--(mmm);
\draw (ppp)--(ppm); \draw[dashed] (mpp)--(mpm); \draw[dashed] (pmp)--(pmm); \draw (mmp)--(mmm);
\draw (5.1,2.1)--(5.9,2.1) node[right] {$+1$};
\draw[dashed] (5.1,1.5)--(5.9,1.5) node[right] {$-1$};
\foreach \v in {ppp,pmm,mpm,mmp} \fill (\v) circle (2.3pt);
\foreach \v in {mmm,mpp,pmp,ppm} \filldraw[fill=white] (\v) circle (2.3pt);
\node[below left] at (ppp) {${+}{+}{+}$};
\node[below right] at (mpp) {${-}{+}{+}$};
\node[above left] at (pmp) {${+}{-}{+}$};
\node[below right] at (mmp) {${-}{-}{+}$};
\node[above left] at (ppm) {${+}{+}{-}$};
\node[right] at (mpm) {${-}{+}{-}$};
\node[above left] at (pmm) {${+}{-}{-}$};
\node[above right] at (mmm) {${-}{-}{-}$};
\end{tikzpicture}%
\EndRectangleFigure
\caption{The cube $\{\pm1\}^3$ for $n=3$\RectangleCaptionPeriod{} Filled vertices are the even
strings, the outputs of row~$0$; open vertices are the odd strings, the
outputs of row~$1$; edges join strings at Hamming distance one. The edge
between an even string $s$ and an odd string $y$ carries the sign
$\varepsilon_{sy}$ of \eqref{eq:signs}: dashed edges have sign $-1$, solid
edges $+1$. Every square face contains an odd number of dashed edges, which
is the relation \eqref{eq:face}. It makes the vectors $\phi_y$ orthonormal,
and it makes the transport of bases along the edges in
Section~\ref{sec:rigidity} independent of the path.}
\label{fig:cube}
\end{figure}
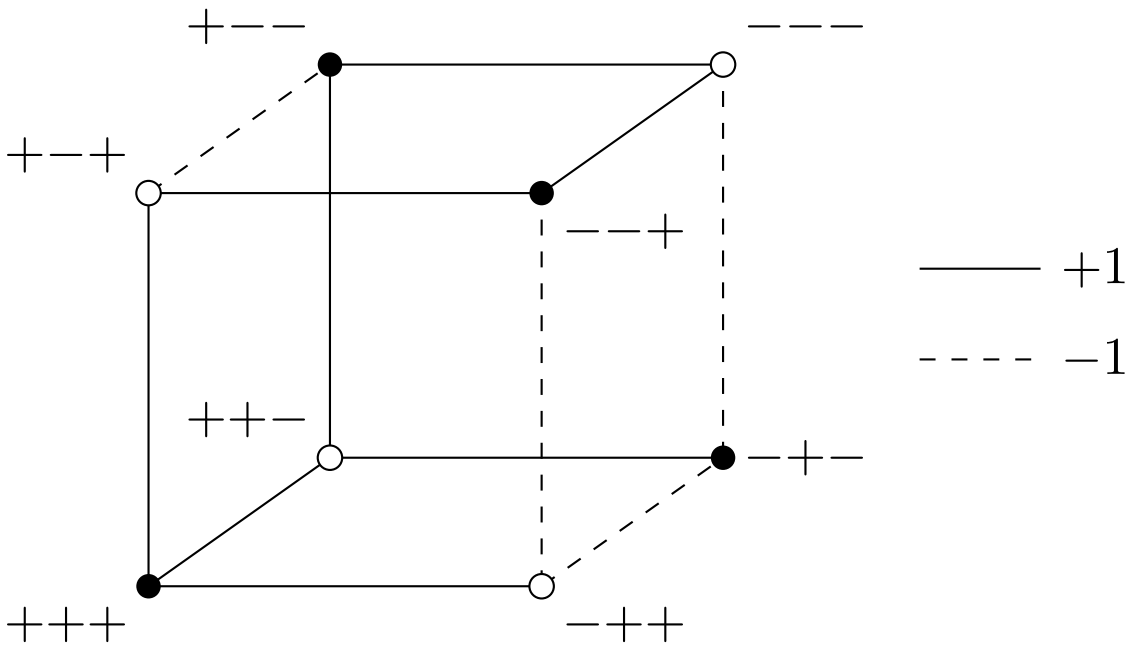

For $n\ge2$ we next define the reference strategy. It is built from the two orthonormal
bases of the random access codes of Suzuki \cite[Sec.~III.A]{Suzuki}: even
inputs are sent to a computational basis and odd inputs to normalized signed
sums of their $n$ even neighbours. Let $d\coloneqq2^{n-1}$, and let
$\{\ket s:s\in\cE\}$ be an orthonormal basis of $\mathbb C^d$ indexed by the
even strings. For a string $u$ and $j\in[n]$, let $u^{(j)}$ be the string
obtained from $u$ by changing the sign of its $j$th entry, and let $d_H$
denote the Hamming distance. An even string $s$ and an odd string $y$ are
adjacent, or neighbours, if $d_H(s,y)=1$, that is, if $y=s^{(j)}$ for some $j$. To such a
pair we assign the sign
\begin{equation}\label{eq:signs}
\varepsilon_{sy}\coloneqq\prod_{k<j}s_k\qquad(y=s^{(j)}),
\end{equation}
where an empty product is $1$. Since $s$ and $y$ agree in the coordinates
$k<j$, the product is the same for $y$ in place of $s$. Two even strings $s$
and $s'$ at distance $2$ have exactly two common neighbours $y$ and $y'$, and
the four strings form a square face of the cube $\{\pm1\}^n$
(Figure~\ref{fig:cube}). On every such face the signs satisfy the relation
that makes the vectors $\phi_y$ defined below orthonormal:
\begin{equation}\label{eq:face}
\varepsilon_{sy}\,\varepsilon_{s'y}\,\varepsilon_{s'y'}\,\varepsilon_{sy'}=-1 .
\end{equation}
Indeed, write $s'=(s^{(i)})^{(k)}$ with $i<k$, $y=s^{(i)}$ and $y'=s^{(k)}$.
The edges $sy$ and $s'y'$ point in direction $i$ and carry the same sign
$\prod_{l<i}s_l$, while the edges $sy'$ and $s'y$ point in direction $k$ and
carry $\prod_{l<k}s_l$ and $\prod_{l<k}s'_l=-\prod_{l<k}s_l$, because $s'$
differs from $s$ in the coordinate $i<k$. Put
\begin{equation}\label{eq:phi}
\ket{\phi_y}\coloneqq\frac1{\sqrt n}\sum_{j=1}^n\varepsilon_{y^{(j)}y}\ket{y^{(j)}}\quad(y\in\cO),
\qquad (U_0)_{sy}\coloneqq\langle s|\phi_y\rangle ,
\end{equation}
so that $U_0$ is a real $d\times d$ matrix with rows indexed by $\cE$ and
columns indexed by $\cO$. A superscript $0$ marks reference objects:
\begin{gather}
P_s^0\coloneqq\ket s\bra s,\qquad Q_y^0\coloneqq\ket{\phi_y}\bra{\phi_y},\qquad
D_j^0\coloneqq\sum_{s\in\cE}s_jP_s^0,\qquad C_j^0\coloneqq\sum_{y\in\cO}y_jQ_y^0,\notag\\
X_j^0\coloneqq D_j^0+C_j^0,\qquad B_j^0\coloneqq\frac{(X_j^0)^{\Tp}}{2\beta_n},\qquad
\ket{\Phi_d}\coloneqq\frac1{\sqrt d}\sum_{s\in\cE}\ket{s,s}.\label{eq:reference}
\end{gather}
In the reference strategy the players share $\Phi_d$, Alice measures row $0$
with the projections $P_s^0$ and row $1$ with the projections $Q_y^0$, and
Bob measures the observable $B_j^0$ in column $j$, that is,
$F_{b|j}=(\Id+bB_j^0)/2$. The reference projections and observables in \eqref{eq:reference} are real
symmetric, so the transpose in $B_j^0$, taken in the basis $\{\ket s\}$, acts
trivially. We keep it, as in \cite[Sec.~2]{EZ}, because it is
the form in which $\Phi_d$ moves an operator from one player to the other:
$(A\otimes\Id)\ket{\Phi_d}=(\Id\otimes A^{\Tp})\ket{\Phi_d}$.

The vectors $\ket s$ and $\ket{\phi_y}$ form Suzuki's two bases. When the bit $0$
is read as the sign $+1$, the signs
\eqref{eq:signs} are the nonzero entries of Suzuki's matrix $A_n$, a real
symmetric matrix indexed by all $2^n$ strings whose entries vanish except
between strings at Hamming distance one and whose square is $n\Id$
\cite[Sec.~III.A and Appendix~A]{Suzuki}. The observables $B_j^0$ are his decoders
\cite[Sec.~III.B]{Suzuki}, and their success probability $(1+\beta_n)/2$, the
same for every input and every coordinate, is computed in
\cite[Sec.~III.C]{Suzuki} by means of \cite[Lemma~1]{Suzuki}. We include a
short verification. We write $\ac{A}{B}=AB+BA$ for the anticommutator.

\begin{lemma}[Reference identities]\label{lem:reference}
Let $n\ge2$. The matrix $U_0$ is orthogonal, and for every $j\in[n]$,
\begin{equation}\label{eq:construction}
\ac{D_j^0}{C_j^0}=2\Bigl(1-\frac2n\Bigr)\Id_d,\qquad (X_j^0)^2=4\beta_n^2\,\Id_d .
\end{equation}
Consequently each $B_j^0$ is a reflection,
$\langle\Phi_d|\sum_{j=1}^nX_j^0\otimes B_j^0|\Phi_d\rangle=2n\beta_n$, and
the reference strategy wins with probability $p_n$.
\end{lemma}

\begin{proof}
The orthogonality of $U_0$ and the anticommutator identity are statements
about the overlaps between the two bases, which the relation \eqref{eq:face}
on the square faces controls. The
columns of $U_0$ are the coordinate vectors of the $\phi_y$, which have unit
length. For distinct $y,y'\in\cO$,
$\langle\phi_y|\phi_{y'}\rangle=n^{-1}\sum_s\varepsilon_{sy}\varepsilon_{sy'}$,
the sum running over the even strings adjacent to both. There is no such
string unless $d_H(y,y')=2$, and then there are exactly two, which form a
square face with $y$ and $y'$; their terms cancel by \eqref{eq:face}. Hence
$U_0$ is orthogonal.

For the anticommutator we compute matrix entries in the basis $\ket s$. Each
$\ket s$ has overlap $\pm n^{-1/2}$ with the $n$ vectors $\phi_{s^{(k)}}$ and
is orthogonal to the others, and $s^{(k)}$ has $j$th entry $s_j$ for $k\ne j$
and $-s_j$ for $k=j$. Hence $\langle s|C_j^0|s\rangle=(n-2)s_j/n$ and
$\langle s|\ac{D_j^0}{C_j^0}|s\rangle=2(n-2)/n$. For $s\ne s'$,
$\langle s|\ac{D_j^0}{C_j^0}|s'\rangle=(s_j+s'_j)\langle s|C_j^0|s'\rangle$,
which vanishes if $s_j\ne s'_j$. If $s_j=s'_j$, then
$\langle s|C_j^0|s'\rangle=n^{-1}\sum_yy_j\varepsilon_{sy}\varepsilon_{s'y}$
over the common neighbours $y$, which exist only if $d_H(s,s')=2$. The two
common neighbours differ from $s$ in one of the two coordinates where $s$ and
$s'$ differ, so both have $j$th entry $s_j$, and their terms cancel by
\eqref{eq:face}. This proves the first identity in \eqref{eq:construction},
and the second follows from
$(X_j^0)^2=(D_j^0)^2+(C_j^0)^2+\ac{D_j^0}{C_j^0}=4(1-1/n)\Id$.

Thus $B_j^0$ is a real symmetric matrix with square $\Id$. Since
$\langle\Phi_d|A\otimes B|\Phi_d\rangle=\Tr(AB^{\Tp})/d$, column $j$
contributes $\Tr\bigl((X_j^0)^2\bigr)/(2\beta_nd)=2\beta_n$ to $\langle
S\rangle$, and by \eqref{eq:score} the winning probability is
$\frac12+2n\beta_n/(4n)=p_n$.
\end{proof}

On $\Phi_d$, Alice obtains each outcome with probability $1/d$, and an
outcome $s$ of row $0$ leaves Bob with the state $(P_s^0)^{\Tp}=P_s^0$, an
outcome $y$ of row $1$ with $Q_y^0$; these are the states of Suzuki's code.
For $n=2$ the reference operators are those of the CHSH game: in the basis
$\ket{(+,+)},\ket{(-,-)}$ one has $D_1^0=D_2^0=\operatorname{diag}(1,-1)$,
$C_1^0=-C_2^0$ is the real symmetric matrix with zero diagonal and unit
off-diagonal entries, and $B_{1,2}^0=(D_1^0\pm C_1^0)/\sqrt2$. For $n=3$,
conjugation by $D_2^0$ fixes every $P_s^0$ and carries $Q_y^0$ to the
projection $Q_a^0$ of \cite[Sec.~2]{EZ} with $y=-\alpha_a$, where $\alpha_a$
are the even strings in the order used there; \cite[Sec.~7]{EZ} records the
same map for Suzuki's three-bit code.

\begin{theorem}[Exact value]\label{thm:value}
For every integer $n\ge2$,
\begin{equation}\label{eq:value}
\omega_Q(2,n)=\omega_{\mathrm{qc}}(2,n)=\omega_{1+AB}(2,n)=p_n=\frac{1+\sqrt{1-1/n}}2 .
\end{equation}
The reference strategy, whose shared state is maximally entangled of local
dimension $2^{n-1}$, attains this value in each of the three models.
\end{theorem}

For $n=1$ the three values equal $1/2=p_1$. Indeed, Alice's answer in row
$x$ is the single sign $r_x$, and Bob's legal answers $(b,c_1b)$ agree with
$r_0$ in row $0$ exactly when $b=r_0$ and with $r_1$ in row $1$ exactly when
$b=c_1r_1=-r_0$, by \eqref{eq:inconsistent}. Since in each of the three models
the distribution of Bob's answer does not depend on Alice's row, the winning
probability is exactly $1/2$. Together with Theorem~\ref{thm:value}, this
proves Conjecture~17 of \cite{AW}: the expression \cite[Eq.~(34)]{AW} is the
value of the level $1+AB$ relaxation for every $n\ge1$. For $n=2$ and $n=3$,
Theorem~\ref{thm:value} recovers the CHSH value $(2+\sqrt2)/4$
\cite[Theorem~15 and Corollary~16]{AW} and the three-column value of
\cite[Theorem~2.1 and Corollary~3.3]{EZ}.

The second theorem describes every finite-dimensional strategy that attains
$p_n$. The statistics of a strategy depend on its measurement effects only
through their compressions to the supports of the players' reduced states, a
point already made by Mayers and Yao \cite[Sec.~III]{MY}, so a description of
the measurements of an optimal strategy can concern only these supports. We
call the support
of the reduced state of a player the occupied support of that player.

\begin{theorem}[Rigidity]\label{thm:rigidity}
Let $n\ge2$ and $d=2^{n-1}$. Every finite-dimensional tensor-product strategy
that wins with probability $p_n$, with arbitrary POVMs and a purification
$\psi_{ABE}$ of the shared state, admits isometries $V_A$ and $V_B$ of
Alice's and Bob's local spaces into $\mathbb C^d_{A_0}\otimes\mathcal H_{A'}$
and $\mathbb C^d_{B_0}\otimes\mathcal H_{B'}$ with the following properties.
\begin{enumerate}
\item[(i)] For some unit vector $\ket\eta$ on $A'B'E$,
\begin{equation}\label{eq:extract}
(V_A\otimes V_B\otimes\Id_E)\,\psi_{ABE}=\ket{\Phi_d}_{A_0B_0}\otimes\ket\eta_{A'B'E}.
\end{equation}
\item[(ii)] The original measurement effects leave the occupied supports
invariant, and $V_A$ and $V_B$ map these supports onto
$\mathbb C^d\otimes\mathcal K_A$ and $\mathbb C^d\otimes\mathcal K_B$ for
subspaces $\mathcal K_A\subseteq\mathcal H_{A'}$ and
$\mathcal K_B\subseteq\mathcal H_{B'}$.
\item[(iii)] On $\mathbb C^d\otimes\mathcal K_A$, Alice's conjugated effects $V_AM_{s|0}V_A^*$ and
$V_AM_{y|1}V_A^*$ for the output $s\in\cE$ of row $0$ and the output
$y\in\cO$ of row $1$ are $P_s^0\otimes\Id$ and $Q_y^0\otimes\Id$.
\item[(iv)] On $\mathbb C^d\otimes\mathcal K_B$, Bob's conjugated effect $V_BF_{b|j}V_B^*$ for the output
$b$ in column $j$ is $\frac12(\Id+bB_j^0)\otimes\Id$.
\item[(v)] Each occupied support has dimension divisible by $d$; in
particular, the smallest local dimension of an optimal strategy is $d$.
\item[(vi)] Conversely, every strategy that takes the form (i) to (iv) under
some local isometries wins with probability $p_n$.
\end{enumerate}
\end{theorem}

On the occupied supports, up to local isometries,
every optimal finite-dimensional strategy is the reference strategy
with an ancillary system attached, and Eve's system belongs to the ancillary
part.
Identifying each even string with its first $n-1$ entries, read as bits,
identifies $\mathbb C^d$ with $(\mathbb C^2)^{\otimes(n-1)}$ and $\Phi_d$ with
the tensor product of $n-1$ Bell pairs $\Phi_2$.
In this factorization each $P_s^0$ is a product of one-qubit projections.
For $n\ge3$ the row-$1$ projectors $Q_y^0$ and Bob's observables $B_j^0$
are nonproduct operators in this factorization.
Both the vector $\phi_y$ spanning the range of $Q_y^0$ and the image
$B_j^0\ket s$ of a product vector are entangled. Each has $n$ nonzero
computational-basis amplitudes, with both bit values occurring in every
coordinate, whereas a product vector with this property has $2^{n-1}$
nonzero amplitudes.
For $n=2$, the rigidity theorem recovers the CHSH self-test of one Bell pair and its
optimal measurements \cite{PR,MYS}.
For $n=3$, Theorem~\ref{thm:rigidity} is \cite[Theorem~2.1]{EZ}, up to
the conjugation by $D_2^0$ described after Lemma~\ref{lem:reference}.

Theorem~\ref{thm:value} is proved in Section~\ref{sec:sos}.
Lemma~\ref{lem:reference} gives the lower bound; the identity of
Theorem~\ref{thm:sos} gives the upper bound, which Corollary~\ref{cor:relaxed}
transfers to commuting-operator strategies and to the relaxation, whose value
is the largest of the three by \eqref{eq:chain}.
Theorem~\ref{thm:rigidity} is proved in Section~\ref{sec:rigidity} from a
second upper bound, Proposition~\ref{prop:elementary}, which holds for
finite-dimensional strategies. Its equality conditions determine Bob's side
of an optimal strategy (Lemmas~\ref{lem:support} and \ref{lem:canonical}),
and the end of that section returns from Bob's side to the shared state and
to Alice's measurements. The main step, in Lemma~\ref{lem:canonical}, is the
transport of bases along the edges of the cube, which the face relation
\eqref{eq:face} makes independent of the path.

\section{A sum-of-squares certificate for every number of columns}\label{sec:sos}
With $\beta_n=\sqrt{1-1/n}$, the score formula \eqref{eq:score} turns the upper
bound in Theorem~\ref{thm:value} into $\langle S\rangle\le2n\beta_n$ in each
of the three models. We
prove this by writing the gap $2n\beta_n\Id-S$ as a positive combination of
squares of Hermitian operators, the residuals. Positivity of squares then gives the bound for
every projective commuting-operator strategy. The same identity bounds the
relaxation, because its residuals are linear combinations of the words of
level $1+AB$, and its expansion uses only the constraints of that level:
orthogonality and completeness inside each measurement and commutation
between the players. The residuals are built from the operators $X_T$ of
subsets $T\subseteq[n]$, which we define first.

For $T\subseteq[n]$ put
\begin{equation}\label{eq:XT}
D_T\coloneqq\prod_{j\in T}D_j,\qquad C_T\coloneqq\prod_{j\in T}C_j,\qquad X_T\coloneqq D_T+C_T ,
\end{equation}
with $D_\emptyset=C_\emptyset\coloneqq\Id$, and write
$T^c\coloneqq[n]\setminus T$. Thus $X_{\{j\}}=X_j$, $X_\emptyset=2\Id$ and
$X_{[n]}=0$ by \eqref{eq:relations}. For projective measurements
$D_T=\sum_ss_TM_{s|0}$ and $C_T=\sum_yy_TM_{y|1}$, where
$u_T\coloneqq\prod_{j\in T}u_j$; each $X_T$ is therefore linear in the
outcome projectors of the two rows, whatever the size of $T$. We view the
subsets of $[n]$ as the vertices of a cube. Writing $\triangle$ for symmetric
difference, we join $T$ to $T\triangle\{j\}$ for each $j\in[n]$. The layer
of $T$ is $|T|$. Complementary subsets
are related by the row identity
\begin{equation}\label{eq:rowid}
X_UX_V+X_{U^c}X_{V^c}=2X_{U\triangle V}\qquad(U,V\subseteq[n]).
\end{equation}
Indeed, $D_{U^c}=D_U$ and $C_{U^c}=-C_U$ by \eqref{eq:relations}, so the left
side equals $(D_U+C_U)(D_V+C_V)+(D_U-C_U)(D_V-C_V)=2D_UD_V+2C_UC_V$. The
products of an operator of row $0$ with one of row $1$ cancel without being
reduced, and $D_UD_V=D_{U\triangle V}$ and $C_UC_V=C_{U\triangle V}$ use only
relations inside one row. For $n=3$, $X_{\{j\}^c}$ is the operator $Y_j$ of
\cite[Sec.~3]{EZ}.

The certificate has one residual for each nonempty proper subset $T$. The
residual $R_T$ of Theorem~\ref{thm:sos} couples $X_T$ to its $n$ neighbours
$X_{T\triangle\{j\}}$ through Bob's reflections $B_j$, and it is chosen to
vanish on the reference strategy, so that the bound is attained there.
Expanding $R_T^2$ produces three kinds of terms. The terms without Bob's
operators pair a subset with its complement through \eqref{eq:rowid}. The
terms with two of Bob's operators produce, after the same pairing, multiples
of the identity and one remaining operator that is quadratic in Bob's
reflections. The terms with one of Bob's operators sit on the edges of the
cube of subsets, and the weights $\mu_\ell$ are fixed by requiring them to
cancel on every edge between two nonempty proper subsets. Only the edges at
$\emptyset$ and at $[n]$ escape this cancellation: those at $\emptyset$
produce $S$, and those at $[n]$ contribute nothing because $X_{[n]}=0$. Two
further squares, of the endpoint residuals $R_\emptyset$ and $R_{[n]}$ of
Theorem~\ref{thm:sos}, finally cancel the remaining quadratic operator and
contribute to the constant and to the coefficient of $S$.

\begin{theorem}[Sum-of-squares certificate]\label{thm:sos}
Let $n\ge2$. Let $D_1,\dots,D_n$ and $C_1,\dots,C_n$ be Hermitian reflections
on a Hilbert space such that the $D_j$ commute with one another, the $C_j$
commute with one another, $D_1\cdots D_n=\Id$ and $C_1\cdots C_n=-\Id$, and
let $B_1,\dots,B_n$ be Hermitian reflections that commute with every $D_i$
and every $C_i$. Define $X_T$ by \eqref{eq:XT} and $S$ by \eqref{eq:bell}.
For every nonempty proper subset $T$ of $[n]$, with $\ell\coloneqq|T|$, put
\begin{equation}\label{eq:residual}
v_{T,j}\coloneqq\mathbf 1_{j\in T}-\frac{2\ell-1}{2(n-1)},\qquad
R_T\coloneqq\beta_n\sum_{j=1}^nv_{T,j}\,X_{T\triangle\{j\}}B_j-\frac12X_T ,
\end{equation}
and put
\begin{equation}\label{eq:endpoint}
R_\emptyset\coloneqq\beta_nS-2(n-1)\Id,\qquad
R_{[n]}\coloneqq\beta_n\sum_{j=1}^nX_{[n]\setminus\{j\}}B_j .
\end{equation}
Let $\mu_1\coloneqq1$ and $\mu_\ell\coloneqq\mu_{\ell-1}(2\ell-3)/(2n-2\ell-1)$
for $2\le\ell\le n-1$, and
\begin{equation}\label{eq:hg}
h_n\coloneqq-\frac12\sum_T\mu_{|T|}\,v_{T,1}v_{T,2},\qquad
g_n\coloneqq\frac{2n-3}{2n-2}+2(n-1)h_n ,
\end{equation}
where $T$ runs over the nonempty proper subsets of $[n]$, as in every sum
over $T$ below. Then $\mu_\ell=\mu_{n-\ell}>0$ for $1\le\ell\le n-1$,
$h_n>0$, and
\begin{equation}\label{eq:sos}
\sum_T\mu_{|T|}R_T^2+h_n\bigl(R_\emptyset^2+R_{[n]}^2\bigr)=2\beta_ng_n\bigl(2n\beta_n\Id-S\bigr).
\end{equation}
In particular $S\le2n\beta_n\Id=2\sqrt{n(n-1)}\,\Id$.
\end{theorem}

The endpoint residuals are the expression defining $R_T$, evaluated at the
two remaining vertices of the cube of subsets and rescaled. At $T=\emptyset$ one has
$v_{\emptyset,j}=1/(2(n-1))$ and $X_\emptyset=2\Id$, so the expression equals
$\beta_nS/(2(n-1))-\Id=R_\emptyset/(2(n-1))$; at $T=[n]$ one has
$v_{[n],j}=-1/(2(n-1))$ and $X_{[n]}=0$, so it equals $-R_{[n]}/(2(n-1))$.
The left side of \eqref{eq:sos} is therefore one weighted sum of squares over
all subsets of $[n]$, with weight $4(n-1)^2h_n$ at the two endpoints.

For $n=4$ the weights of the layers $\ell=1,2,3$ are $1,1/3,1$, and the
offsets $(2\ell-1)/(2(n-1))$ subtracted in \eqref{eq:residual} are
$1/6,1/2,5/6$. On the edge from $\{1\}$ to
$\{1,2\}$, the two contributions to the coefficient of $B_2$ are
$\mu_1v_{\{1\},2}=-1/6$ and $\mu_2v_{\{1,2\},2}=(1/3)(1/2)$, which cancel; on
the edge from $\{1,2\}$ to $\{1,2,3\}$ they are $(1/3)(-1/2)$ and $1/6$. The
weight $1/3$ of the middle layer is exactly what these cancellations require.
The endpoint coefficient is $h_4=11/36$, so $g_4=5/6+11/6=8/3$, and
\eqref{eq:sos} reads
\[
\sum_T\mu_{|T|}R_T^2+\frac{11}{36}\bigl(R_\emptyset^2+R_{[4]}^2\bigr)
=\frac{16}3\beta_4\bigl(8\beta_4\Id-S\bigr),\qquad \beta_4=\frac{\sqrt3}2 ,
\]
which gives $p_4=(2+\sqrt3)/4\approx0.9330$, the entry of \cite[Table~2]{AW}.
For $n=2$ there is a single layer, $h_2=1/4$ and $g_2=1$, and \eqref{eq:sos}
bounds the CHSH operator. For $n=3$ the weights are constant, $h_3=5/16$ and
$g_3=2$; the gap operator $2\sqrt6\,\Id-S$ is that of
\cite[Theorem~3.1]{EZ}, and \eqref{eq:sos} is a different certificate for it.

\begin{proof}[Proof of Theorem~\ref{thm:sos}]
We first record the properties of the coefficients and then expand the left
side of \eqref{eq:sos} by the number of Bob's operators in each term. The
ratios $(2\ell-3)/(2n-2\ell-1)$ are positive for $2\le\ell\le n-1$, so
$\mu_\ell>0$. With the rising factorial $(a)_0=1$, $(a)_k\coloneqq a(a+1)\cdots(a+k-1)$ for $k\ge1$,
the numbers
\begin{equation}\label{eq:closed}
\tilde\mu_\ell\coloneqq\frac{(-1/2)_\ell\,(-1/2)_{n-\ell}}{(-1/2)_1\,(-1/2)_{n-1}}\qquad(0\le\ell\le n)
\end{equation}
satisfy $\tilde\mu_1=1$ and
$\tilde\mu_\ell/\tilde\mu_{\ell-1}=(\ell-3/2)/(n-\ell-1/2)$, so
$\tilde\mu_\ell=\mu_\ell$ for $1\le\ell\le n-1$. They are symmetric under
$\ell\mapsto n-\ell$, which gives $\mu_\ell=\mu_{n-\ell}$, and
$\tilde\mu_0=\tilde\mu_n=3-2n$.

For a nonempty proper subset $T$ with $|T|=\ell$, write
$v_T\coloneqq(v_{T,1},\dots,v_{T,n})$, $|v_T|^2\coloneqq\sum_jv_{T,j}^2$ and
$\lambda_T\coloneqq\sum_jv_{T,j}$. The
offsets of the layers $\ell$ and $n-\ell$ add up to $1$, so $v_{T^c}=-v_T$.
Moreover,
\begin{equation}\label{eq:vT}
\lambda_T=\frac{n-2\ell}{2(n-1)},\qquad
|v_T|^2+(n-2)\lambda_T^2=\frac n4 .
\end{equation}
For the second identity write
$v_{T,j}=(\mathbf 1_{j\in T}-\frac12)+\lambda_T$; the first
summands have squares $1/4$ and sum $\ell-n/2=-(n-1)\lambda_T$. The numbers $\gamma_{jk}\coloneqq\sum_T\mu_{|T|}v_{T,j}v_{T,k}$ are
invariant under permutations of the coordinates, so
$\gamma_{jj}=\frac1n\sum_T\mu_{|T|}|v_T|^2$ for every $j$ and
$\gamma_{jk}=\gamma_{12}=-2h_n$ for all $j\ne k$. Summing $v_{T,j}v_{T,k}$
over $j\ne k$ gives
\begin{equation}\label{eq:hn}
2n(n-1)h_n=\sum_T\mu_{|T|}\bigl(|v_T|^2-\lambda_T^2\bigr).
\end{equation}
By \eqref{eq:vT} and $|n-2\ell|\le n-2$,
$|v_T|^2-\lambda_T^2=\frac n4-(n-1)\lambda_T^2\ge\frac{3n-4}{4(n-1)}>0$;
hence $h_n>0$ and $g_n>0$.

Every $X_U$ is Hermitian and commutes with every $B_j$, so each residual is
Hermitian, and
\[
R_T^2=\beta_n^2\sum_{j,k}v_{T,j}v_{T,k}X_{T\triangle\{j\}}X_{T\triangle\{k\}}B_jB_k
-\frac{\beta_n}2\sum_jv_{T,j}\ac{X_T}{X_{T\triangle\{j\}}}B_j+\frac14X_T^2 .
\]
We sum the three groups of terms with the weights $\mu_{|T|}$. Where
convenient we replace $T$ by $T^c$, which is allowed because
$\mu_{|T^c|}=\mu_{|T|}$, $v_{T^c}=-v_T$ and $(T\triangle\{j\})^c=T^c\triangle\{j\}$.

\emph{Terms without Bob's operators.} By \eqref{eq:rowid} with $U=V=T$,
$X_T^2+X_{T^c}^2=4\Id$, so
\[
\frac14\sum_T\mu_{|T|}X_T^2=\frac18\sum_T\mu_{|T|}\bigl(X_T^2+X_{T^c}^2\bigr)
=\frac12\Bigl(\sum_T\mu_{|T|}\Bigr)\Id .
\]

\emph{Terms with two of Bob's operators.} The coefficient $v_{T,j}v_{T,k}$ is
the same for $T$ and $T^c$, and \eqref{eq:rowid} with $U=T\triangle\{j\}$ and
$V=T\triangle\{k\}$ gives
$X_UX_V+X_{U^c}X_{V^c}=2X_{\{j\}\triangle\{k\}}$. Hence, averaging the sum over
$T$ with the sum over $T^c$ as before, these terms sum to
\[
\beta_n^2\sum_{j,k}\gamma_{jk}X_{\{j\}\triangle\{k\}}B_jB_k
=2\beta_n^2\Bigl(\sum_T\mu_{|T|}|v_T|^2\Bigr)\Id-2h_n\beta_n^2J,\qquad
J\coloneqq\sum_{j\ne k}X_{\{j,k\}}B_jB_k ,
\]
where $X_\emptyset=2\Id$ and $B_j^2=\Id$ were used on the diagonal.

\emph{Terms with one of Bob's operators.} The anticommutator
$\ac{X_T}{X_{T\triangle\{j\}}}$ belongs to the edge of the cube of subsets
joining $T$ and $T\triangle\{j\}$, and an edge between two nonempty proper
subsets arises from both of its vertices. Let $T'$ be the vertex containing
$j$ and $\ell=|T'|$, so that the other vertex is $T'\setminus\{j\}$. If
$2\le\ell\le n-1$, the total coefficient of
$-\frac{\beta_n}2\ac{X_{T'}}{X_{T'\setminus\{j\}}}B_j$ is
\[
\mu_\ell v_{T',j}+\mu_{\ell-1}v_{T'\setminus\{j\},j}
=\mu_\ell\frac{2n-2\ell-1}{2(n-1)}-\mu_{\ell-1}\frac{2\ell-3}{2(n-1)}=0
\]
by the definition of the weights. The edge from $\emptyset$ to $\{j\}$ arises
only from $T=\{j\}$, with coefficient $\mu_1v_{\{j\},j}=(2n-3)/(2n-2)$, and
$\ac{X_j}{X_\emptyset}=4X_j$. The edge from $[n]\setminus\{j\}$ to $[n]$
arises only from $T=[n]\setminus\{j\}$ and contributes nothing, because
$X_{[n]}=0$. The terms with one of Bob's operators therefore sum to
$-2\beta_n\frac{2n-3}{2n-2}\,S$.

\emph{Endpoint squares.} Expanding and using \eqref{eq:rowid} once more,
\begin{align*}
R_\emptyset^2+R_{[n]}^2
&=\beta_n^2\sum_{j,k}\bigl(X_jX_k+X_{\{j\}^c}X_{\{k\}^c}\bigr)B_jB_k-4(n-1)\beta_nS+4(n-1)^2\Id\\
&=\bigl(4n\beta_n^2+4(n-1)^2\bigr)\Id+2\beta_n^2J-4(n-1)\beta_nS .
\end{align*}

\emph{Collecting terms.} In the left side of \eqref{eq:sos} the coefficient
of $J$ is $-2h_n\beta_n^2+2h_n\beta_n^2=0$, and the coefficient of $S$ is
$-2\beta_n\bigl(\frac{2n-3}{2n-2}+2(n-1)h_n\bigr)=-2\beta_ng_n$, as required.
It remains to show that the constant equals $2\beta_ng_n\cdot2n\beta_n$,
which is $4(n-1)g_n$ because $n\beta_n^2=n-1$. The constant is
\[
\frac12\sum_T\mu_{|T|}+\frac{2(n-1)}n\sum_T\mu_{|T|}|v_T|^2+4n(n-1)h_n ,
\]
and subtracting $4(n-1)g_n=2(2n-3)+8(n-1)^2h_n$ turns $4n(n-1)h_n$ into
$-4(n-1)(n-2)h_n$, which is
$-\frac{2(n-2)}n\sum_T\mu_{|T|}\bigl(|v_T|^2-\lambda_T^2\bigr)$ by \eqref{eq:hn}.
The difference is therefore, by \eqref{eq:vT},
\[
\frac12\sum_T\mu_{|T|}+\frac2n\sum_T\mu_{|T|}\bigl(|v_T|^2+(n-2)\lambda_T^2\bigr)-2(2n-3)
=\sum_T\mu_{|T|}-(4n-6).
\]
Finally, $\sum_T\mu_{|T|}=\sum_{\ell=1}^{n-1}\binom n\ell\tilde\mu_\ell$. Since
$\sum_{k\ge0}(-1/2)_kz^k/k!=(1-z)^{1/2}$ and the product
$(1-z)^{1/2}(1-z)^{1/2}=1-z$ has no term in $z^n$ for $n\ge2$,
\[
\sum_{\ell=0}^n\binom n\ell(-1/2)_\ell(-1/2)_{n-\ell}=0 ,
\]
so $\sum_{\ell=0}^n\binom n\ell\tilde\mu_\ell=0$. With
$\tilde\mu_0=\tilde\mu_n=3-2n$ this gives $\sum_T\mu_{|T|}=4n-6$ and proves
\eqref{eq:sos}. For $n=2$ no edge joins two nonempty proper subsets, and the
computation applies without change. The left side of \eqref{eq:sos} is a
positive combination of squares of Hermitian operators and $2\beta_ng_n>0$,
so $S\le2n\beta_n\Id$.
\end{proof}

We also checked \eqref{eq:sos} computationally for $2\le n\le8$ by expanding
both sides into ordered products of the $D_j$, $C_j$ and $B_j$ and reducing
them by the relations above. After extracting a factor $\beta_n$ from terms
of odd degree in the $B_j$, the rational coefficients agreed term by term.

The residuals vanish on the reference strategy. Indeed, it attains $\langle S\rangle=2n\beta_n$, so the
expectation of the left side of \eqref{eq:sos} in $\Phi_d$ is zero. Hence every
residual annihilates $\Phi_d$ when evaluated on the reference operators. As
$(\Id\otimes B_j^0)\ket{\Phi_d}=(X_j^0/(2\beta_n)\otimes\Id)\ket{\Phi_d}$, this
says that $X_T^0=\sum_jv_{T,j}X^0_{T\triangle\{j\}}X^0_j$ for every nonempty
proper $T$, where $X_U^0$ is defined by \eqref{eq:XT} from the $D_j^0$ and
$C_j^0$: each residual tests a relation among the operators $X_U^0$ that the
reference strategy satisfies.

\begin{corollary}[Commuting-operator and relaxed bounds]\label{cor:relaxed}
For every $n\ge2$, $\omega_{\mathrm{qc}}(2,n)\le p_n$ and
$\omega_{1+AB}(2,n)\le p_n$.
\end{corollary}

\begin{proof}
Consider a commuting-operator strategy. By Lemma~\ref{lem:dilation} we may
assume that its measurements are projective, with the same outcomes and the
same winning probability. The operators \eqref{eq:observables} then satisfy
the hypotheses of Theorem~\ref{thm:sos}: they are Hermitian reflections; the
$D_j$ are functions of one projective measurement and commute, as do the
$C_j$; $D_1\cdots D_n=\sum_sM_{s|0}=\Id$ and
$C_1\cdots C_n=-\sum_yM_{y|1}=-\Id$ because every outcome is legal; and
Alice's operators commute with Bob's. Hence $\langle\psi,S\psi\rangle\le
2n\beta_n$, and $p\le p_n$ by \eqref{eq:score}. For the relaxation, the
expansion of \eqref{eq:sos} uses only the relations \eqref{eq:relations},
commutation inside each row and commutation between the players, and at the
level of moments these are constraints of level $1+AB$ because each row is
one measurement whose outcomes are the legal strings. In particular, every
$X_T$ is linear in the row projectors, so each residual in
Theorem~\ref{thm:sos} is a linear combination of words of level $1+AB$.
The prescribed parities give $D_{U^c}=D_U$ and $C_{U^c}=-C_U$ as identities
between such combinations.
For a feasible moment matrix $\Gamma$, write $L(w_1^*w_2)=\Gamma_{w_1,w_2}$
for its linear functional on products of indexing words. Applying $L$ to
\eqref{eq:sos} expresses $2\beta_ng_n(2n\beta_n-L(S))$
as a nonnegative combination of quadratic forms in that matrix.
Appendix~\ref{app:npa} carries out this bookkeeping.
\end{proof}

\begin{proof}[Proof of Theorem~\ref{thm:value}]
Lemma~\ref{lem:reference} and \eqref{eq:chain} give
$p_n\le\omega_Q(2,n)\le\omega_{\mathrm{qc}}(2,n)$,
and Corollary~\ref{cor:relaxed} gives $\omega_{\mathrm{qc}}(2,n)\le p_n$ and
$\omega_{1+AB}(2,n)\le p_n$. The moment matrix of the reference strategy is
feasible at level $1+AB$, so $\omega_{1+AB}(2,n)\ge p_n$. Thus all three
values equal $p_n$, and the reference strategy attains it in each model.
\end{proof}

To identify the strategies attaining $p_n$, we use a second upper bound,
Proposition~\ref{prop:elementary}. Its equality conditions also apply to the
codes in Section~\ref{sec:codes}.

\section{Rigidity of optimal strategies}\label{sec:rigidity}
Suppose that a finite-dimensional strategy wins with probability $p_n$. In
this section we show that, up to local isometries and ancillary systems, its
shared state contains $\Phi_d$, Alice's two row measurements, each with
$2^{n-1}$ outcomes, are the reference projections $P_s^0$ and $Q_y^0$, and
Bob's $n$ binary column measurements are the reference observables $B_j^0$,
all on the occupied supports. These are the conclusions of
Theorem~\ref{thm:rigidity}; they are restricted to the occupied supports
because the statistics do not depend on the effects elsewhere. The proof has
four stages. First, we prove an upper bound from the pretty good measurement
on Bob's side of the game, with explicit equality conditions. Second, these
conditions determine Bob's side on his occupied support: two families of
orthogonal projections indexed by the even and by the odd strings, all of the
same rank, which a transport of bases along the edges of the cube brings to
the reference form. Third, the
classification is lifted to the shared state, to Eve's system and to Alice's
original measurements. Fourth, the dimensions are read off.

The first stage replaces the strategy by objects on Bob's side. For a
finite-dimensional strategy as in Section~\ref{sec:game} put
\begin{equation}\label{eq:bobstates}
\sigma_s\coloneqq\tfrac12\Tr_A\bigl[(M_{s|0}\otimes\Id)\rho_{AB}\bigr],\qquad
\sigma_y\coloneqq\tfrac12\Tr_A\bigl[(M_{y|1}\otimes\Id)\rho_{AB}\bigr],\qquad
\tau\coloneqq\rho_B=\Tr_A\rho_{AB} .
\end{equation}
Thus $\sigma_u$ is Bob's conditional state after Alice obtains the string $u$
in the row whose outcomes have the parity of $u$, weighted by the probability of that outcome and by the
probability $1/2$ of the row. Since Alice's effects in each row sum to the
identity, the even and the odd conditional states have the same sum $\tau/2$.
With the Hermitian contraction $B_j=F_{+|j}-F_{-|j}$ of
\eqref{eq:observables}, the winning
probability \eqref{eq:winprob} becomes
$p=\frac12+\frac1{2n}\sum_jt_j$, where
$t_j\coloneqq\sum_uu_j\Tr(\sigma_uB_j)$, so the winning probability depends on the
strategy only through $(\sigma_u)$ and $(B_j)$. The next proposition bounds it
in these terms. It is stated for arbitrary families of this kind, so that
Section~\ref{sec:codes} can apply it to codes. It compares the string that
Alice obtains with the string returned by the pretty good measurement of
Bob's conditional states (the measurement $(G_w)_w$ defined in the
proposition), and bounds the mean Hamming distance between the two strings
from below, using the equal parity sums, and from above in terms of the
winning probability.

\begin{proposition}[Pretty good measurement bound]\label{prop:elementary}
Let $n\ge2$ and let $\mathcal H$ be a finite-dimensional Hilbert space. Let
$\sigma_u$, $u\in\{\pm1\}^n$, be positive operators on $\mathcal H$ such that
\begin{equation}\label{eq:assemblage}
\sum_{s\in\cE}\sigma_s=\sum_{y\in\cO}\sigma_y=\frac12\tau,\qquad\Tr\tau=1,
\end{equation}
and let $B_1,\dots,B_n$ be Hermitian contractions on $\mathcal H$. Put
\[
t_j\coloneqq\sum_{u\in\{\pm1\}^n}u_j\Tr(\sigma_uB_j),\qquad
\beta\coloneqq\frac1n\sum_{j=1}^nt_j .
\]
On the support $\mathcal H_\tau$ of $\tau$ let
$G_w\coloneqq\tau^{-1/2}\sigma_w\tau^{-1/2}$, and put
$\pi(u,w)\coloneqq\Tr(\sigma_uG_w)$. Then $\pi$ is a probability distribution
on pairs of strings, the strings $u$ and $w$ have different parities with
probability exactly $\frac12$ under $\pi$, and
\begin{equation}\label{eq:hamming}
\frac12\le\sum_{u,w}\pi(u,w)\,d_H(u,w)\le\frac n2\bigl(1-\beta^2\bigr).
\end{equation}
In particular $\beta\le\beta_n$, and if $\beta=\beta_n$, then $\pi(u,w)=0$
whenever $d_H(u,w)\ge2$.
\end{proposition}

Here $(G_w)_w$ is the pretty good measurement of the ensemble $(\sigma_w)_w$,
and $\pi(u,w)$ is the joint probability of the string $u$, drawn with weight
$\Tr\sigma_u$, and the outcome $w$ of this measurement. For a strategy, $\beta$ is its bias by the
computation above, so Proposition~\ref{prop:elementary} gives a second proof
that $\omega_Q(2,n)\le p_n$. The second inequality in \eqref{eq:hamming} is
the pretty good measurement estimate of Tan and Jafar \cite[Lemma~1]{TJ}.
They state it for uniformly distributed input strings and encodings of
dimension at most $2^m$ with $m<n$; its statement and proof hold in every
finite dimension. Their proof follows Lin and de Wolf \cite[Theorem~2]{LdW}
and uses a bound of Renes \cite{Renes}. We include a short proof, which allows
arbitrary weights within each parity class and whose equality conditions drive
the rest of the section. The
first inequality is where the equal parity sums in \eqref{eq:assemblage}
enter: under $\pi$ the parity of $u$ is independent of the
measured string.

\begin{proof}
Every $\sigma_u$ is supported in $\mathcal H_\tau$, since $\sigma_u\le\tau/2$ by
\eqref{eq:assemblage}; we work on $\mathcal H_\tau$, where $\tau$ is
invertible, and write $\Pi$ for the projection onto $\mathcal H_\tau$. The
operators $G_w$ are positive with $\sum_wG_w=\Id_{\mathcal H_\tau}$, and
$\sum_u\sigma_u=\tau$, so $\pi(u,w)\ge0$ and $\sum_{u,w}\pi(u,w)=\Tr\tau=1$.
With $\hat\sigma_u\coloneqq\tau^{-1/4}\sigma_u\tau^{-1/4}$ we have
$\pi(u,w)=\Tr(\hat\sigma_u\hat\sigma_w)$. For fixed $w$, \eqref{eq:assemblage}
gives $\sum_{s\in\cE}\pi(s,w)=\sum_{y\in\cO}\pi(y,w)=\frac12\Tr(\tau G_w)$, so
the parity of $u$ is uniform and independent of $w$. The
distance $d_H(u,w)$ is odd exactly when $u$ and $w$ have different parities,
which therefore happens with probability $\frac12$; since $d_H(u,w)\ge1$
whenever it is odd, the mean of $d_H$ is at least $\frac12$.

For the second inequality put $\Lambda_j\coloneqq\sum_uu_j\sigma_u$ and
$\hat\Lambda_j\coloneqq\tau^{-1/4}\Lambda_j\tau^{-1/4}=\sum_uu_j\hat\sigma_u$,
and let $\tilde B_j\coloneqq\Pi B_j\Pi$ be the compression of $B_j$ to
$\mathcal H_\tau$, a Hermitian contraction there. Since $\Lambda_j$ is
supported in $\mathcal H_\tau$,
\[
t_j=\Tr(\Lambda_jB_j)=\Tr\bigl(\hat\Lambda_j\,\tau^{1/4}\tilde B_j\tau^{1/4}\bigr).
\]
Both operators in the last trace are Hermitian. In the Hilbert--Schmidt norm,
$\|\hat\Lambda_j\|_2^2=\sum_{u,w}u_jw_j\,\pi(u,w)$, while
\begin{equation}\label{eq:contraction}
1-\bigl\|\tau^{1/4}\tilde B_j\tau^{1/4}\bigr\|_2^2
=\Tr\bigl(\tau(\Id-\tilde B_j^2)\bigr)+\tfrac12\bigl\|[\tau^{1/2},\tilde B_j]\bigr\|_2^2\ge0 ,
\end{equation}
where the equality follows by expanding the commutator and using $\Tr\tau=1$,
and the inequality holds because $\tilde B_j^2\le\Id$. The Cauchy--Schwarz inequality for the
Hilbert--Schmidt inner product, and then for the sum over $j$, gives
\begin{align*}
n^2\beta^2=\Bigl(\sum_jt_j\Bigr)^2&\le n\sum_jt_j^2\le n\sum_j\|\hat\Lambda_j\|_2^2\\
&=n\sum_{u,w}\pi(u,w)\sum_ju_jw_j=n\sum_{u,w}\pi(u,w)\bigl(n-2d_H(u,w)\bigr),
\end{align*}
which is the second inequality of \eqref{eq:hamming}. The two inequalities
together give $n^2\beta^2\le n(n-1)$, that is, $\beta\le\beta_n$.

If $\beta=\beta_n$, both inequalities of \eqref{eq:hamming} are equalities.
The integer $d_H-\mathbf 1_{d_H\text{ odd}}=2\lfloor d_H/2\rfloor$ is
nonnegative and, by the first part, has mean $\frac12-\frac12=0$ under $\pi$.
It vanishes exactly when $d_H\le1$, so $\pi(u,w)=0$ whenever $d_H(u,w)\ge2$.
\end{proof}

\begin{remark}[Near-optimal strategies]\label{rem:tail}
In the setting of Proposition~\ref{prop:elementary},
\[
\sum_{d_H(u,w)\ge2}\pi(u,w)\le\frac{n(1-\beta^2)-1}4 .
\]
Indeed, $\mathbf 1_{d_H\ge2}\le\lfloor d_H/2\rfloor
=\frac12\bigl(d_H-\mathbf 1_{d_H\text{ odd}}\bigr)$, the odd event has
probability exactly $\frac12$, and \eqref{eq:hamming} bounds the mean of
$d_H$. At $\beta=\beta_n$ the right side vanishes, which recovers the
condition $\pi(u,w)=0$ for $d_H(u,w)\ge2$ of Proposition~\ref{prop:elementary},
the first equality condition used below; Section~\ref{sec:conclusion} takes
this bound as the first step towards a quantitative form of
Theorem~\ref{thm:rigidity}.
\end{remark}

At the optimum, the vanishing of $\pi$ at distance at least two separates the
supports of the conditional states, and the equality cases of the two
Cauchy--Schwarz inequalities tie Bob's observables to these supports. The
next lemma collects the consequences.

\begin{lemma}[Equality conditions]\label{lem:support}
In Proposition~\ref{prop:elementary} suppose that $\beta=\beta_n$. For
$s\in\cE$ and $y\in\cO$ let $P_s$ and $Q_y$ be the projections onto the
supports of $\tau^{-1/4}\sigma_s\tau^{-1/4}$ and $\tau^{-1/4}\sigma_y\tau^{-1/4}$,
regarded as operators on $\mathcal H_\tau$. Then:
\begin{enumerate}
\item[(a)] $(P_s)_{s\in\cE}$ and $(Q_y)_{y\in\cO}$ are orthogonal resolutions
of the identity of $\mathcal H_\tau$, every $P_s$ and every $Q_y$ commutes
with $\tau$, and $\sigma_s=\frac12\tau P_s$ and $\sigma_y=\frac12\tau Q_y$;
\item[(b)] each $B_j$ maps $\mathcal H_\tau$ into itself, and its restriction
$\bar B_j$ to $\mathcal H_\tau$ is a reflection commuting with $\tau$ such that
\[
\bar B_j=\frac{\bar D_j+\bar C_j}{2\beta_n},\qquad
\ac{\bar D_j}{\bar C_j}=2\Bigl(1-\frac2n\Bigr)\Id_{\mathcal H_\tau},
\]
where $\bar D_j\coloneqq\sum_{s\in\cE}s_jP_s$ and
$\bar C_j\coloneqq\sum_{y\in\cO}y_jQ_y$;
\item[(c)] $P_sQ_y=0$ if $d_H(s,y)\ge3$, while $P_sQ_yP_s=\frac1nP_s$ and
$Q_yP_sQ_y=\frac1nQ_y$ if $d_H(s,y)=1$;
\item[(d)] all the projections $P_s$ and $Q_y$ have the same rank $m\ge1$; in
particular $\dim\mathcal H_\tau=dm$, where $d=2^{n-1}$.
\end{enumerate}
\end{lemma}

\begin{proof}
We use the objects of the proof of Proposition~\ref{prop:elementary}: the
operators $\hat\sigma_u=\tau^{-1/4}\sigma_u\tau^{-1/4}$ and
$\hat\Lambda_j=\sum_uu_j\hat\sigma_u$, the projection $\Pi$ onto
$\mathcal H_\tau$, the compressions $\tilde B_j=\Pi B_j\Pi$, and the identity
\eqref{eq:contraction}.

(a) By Proposition~\ref{prop:elementary},
$\Tr(\hat\sigma_u\hat\sigma_w)=\|\hat\sigma_u^{1/2}\hat\sigma_w^{1/2}\|_2^2=0$
whenever $d_H(u,w)\ge2$, so $\hat\sigma_u$ and $\hat\sigma_w$ then have
orthogonal supports. Two distinct strings of the same parity are at distance
at least $2$. Hence the supports $P_s\mathcal H_\tau$, $s\in\cE$, are pairwise
orthogonal, and the sum $\sum_s\hat\sigma_s=\tau^{1/2}/2$, which is invertible
on $\mathcal H_\tau$, shows that they span $\mathcal H_\tau$. Multiplying this
sum by $P_s$ on the left or on the right leaves only $\hat\sigma_s$, so
$\hat\sigma_s=\frac12P_s\tau^{1/2}=\frac12\tau^{1/2}P_s$. Thus $P_s$ commutes
with $\tau$, and $\sigma_s=\tau^{1/4}\hat\sigma_s\tau^{1/4}=\frac12\tau P_s$.
The same argument applies to the odd strings.

(b) At $\beta=\beta_n$ every inequality in the proof of
Proposition~\ref{prop:elementary} is an equality. Equality in the
Cauchy--Schwarz inequality for the sum over $j$ gives $t_j=\beta_n$ for every
$j$, and then $\sum_j(\|\hat\Lambda_j\|_2^2-t_j^2)=0$, a sum of nonnegative
terms, gives $\|\hat\Lambda_j\|_2^2=\beta_n^2$. Since
$t_j^2\le\|\hat\Lambda_j\|_2^2\,\|\tau^{1/4}\tilde B_j\tau^{1/4}\|_2^2
\le\|\hat\Lambda_j\|_2^2$ and $t_j>0$, we get
$\|\tau^{1/4}\tilde B_j\tau^{1/4}\|_2=1$, and the equality case of the
Cauchy--Schwarz inequality gives
$\hat\Lambda_j=\beta_n\tau^{1/4}\tilde B_j\tau^{1/4}$. By
\eqref{eq:contraction}, $\Tr(\tau(\Id-\tilde B_j^2))=0$ and
$[\tau^{1/2},\tilde B_j]=0$; as $\tau$ is invertible on $\mathcal H_\tau$,
$\tilde B_j^2=\Id_{\mathcal H_\tau}$, and $\tilde B_j$ commutes with $\tau$. For
$v\in\mathcal H_\tau$ this gives $\|\Pi B_jv\|=\|v\|\ge\|B_jv\|$, so
$(\Id-\Pi)B_jv=0$: $B_j$ maps $\mathcal H_\tau$ into itself, and $\tilde B_j$
is its restriction $\bar B_j$. By (a),
$\hat\Lambda_j=\frac12\tau^{1/2}(\bar D_j+\bar C_j)$, while
$\tau^{1/4}\bar B_j\tau^{1/4}=\tau^{1/2}\bar B_j$; cancelling the invertible
$\tau^{1/2}$ gives $\bar B_j=(\bar D_j+\bar C_j)/(2\beta_n)$. Squaring,
$4\beta_n^2\Id=\bar D_j^2+\bar C_j^2+\ac{\bar D_j}{\bar C_j}
=2\Id+\ac{\bar D_j}{\bar C_j}$, which is the anticommutator identity.

(c) Strings of different parity are at odd distance, so $P_sQ_y=0$ when
$d_H(s,y)\ge3$, by the orthogonality of supports shown in the first sentence
of the proof of (a). Fix $s\in\cE$ and $j\in[n]$.
Compressing the anticommutator identity by $P_s$ and using
$\bar D_jP_s=s_jP_s$ gives $s_jP_s\bar C_jP_s=(1-2/n)P_s$. Only the $n$
neighbours $s^{(k)}$ of $s$ contribute to
$P_s\bar C_jP_s=\sum_yy_jP_sQ_yP_s$, and
$\sum_kP_sQ_{s^{(k)}}P_s=P_s\bigl(\sum_yQ_y\bigr)P_s=P_s$. The neighbour
$s^{(k)}$ has $j$th entry $s_j$ if $k\ne j$ and $-s_j$ if $k=j$, so
\[
s_jP_s\bar C_jP_s=P_s-2P_sQ_{s^{(j)}}P_s=\Bigl(1-\frac2n\Bigr)P_s ,
\]
that is, $P_sQ_{s^{(j)}}P_s=P_s/n$. Every edge of the cube has this form for
some $s$ and $j$, and the same argument with the parities exchanged gives
$Q_yP_sQ_y=Q_y/n$.

(d) For adjacent $s$ and $y$, the map $\sqrt n\,P_s$ restricted to
$Q_y\mathcal H_\tau$ is an isometry into $P_s\mathcal H_\tau$, because
$nQ_yP_sQ_y=Q_y$, and its adjoint, $\sqrt n\,Q_y$ restricted to
$P_s\mathcal H_\tau$, is an isometry because $nP_sQ_yP_s=P_s$. Hence it is
unitary, and adjacent projections have the same rank. The cube is connected,
so all ranks are equal to some $m$, and $m\ge1$ because the $P_s$ resolve the
identity of the nonzero space $\mathcal H_\tau$. Since there are $d$ even
strings, $\dim\mathcal H_\tau=dm$.
\end{proof}

For $n=3$, part (b) is the relation $\ac{D_j}{C_j}=\frac23\Id$ of
\cite[Lemma~4.1]{EZ}, and part (c) is the overlap relation in the proof of
\cite[Lemma~4.2]{EZ}, here on Bob's side of the game.

Lemma~\ref{lem:support} gives two orthogonal decompositions of
$\mathcal H_\tau$ into $d$ blocks of dimension $m$, one indexed by the even
and one by the odd strings, which overlap only along the edges of the cube
$\{\pm1\}^n$; on an edge $\{s,y\}$, $\sqrt n\,P_s$ restricted to
$Q_y\mathcal H_\tau$ is a unitary map onto $P_s\mathcal H_\tau$. To identify
these decompositions with the reference decompositions, it remains to choose
an orthonormal basis of each block so that every edge unitary becomes a
scalar multiple of the identity. This is a question of transport along the
edges of the cube: carrying a basis along two paths between the same blocks
must give the same result. Around a square face
the two transports differ by the factor $-1$, and the signs $\varepsilon_{sy}$,
whose product over each face is $-1$ by \eqref{eq:face}, remove this
discrepancy (Figure~\ref{fig:cube}). Once such bases exist, the
projections, Bob's observables and $\tau$ take the reference form.

\begin{lemma}[Reference form]\label{lem:canonical}
Under the hypotheses of Lemma~\ref{lem:support} there are a unitary
$W\colon\mathbb C^d\otimes\mathbb C^m\to\mathcal H_\tau$ and a positive
definite density matrix $\xi$ on $\mathbb C^m$ such that, for all $s\in\cE$,
$y\in\cO$ and $j\in[n]$,
\begin{equation}\label{eq:canonical}
W^*P_sW=P_s^0\otimes\Id_m,\qquad W^*Q_yW=Q_y^0\otimes\Id_m,\qquad
W^*\bar B_jW=B_j^0\otimes\Id_m,\qquad W^*\tau W=\frac{\Id_d}d\otimes\xi .
\end{equation}
The $*$-algebra generated by the projections $P_s$ and $Q_y$ is
$W\bigl(M_d(\mathbb C)\otimes\Id_m\bigr)W^*$, and $\Tr\sigma_u=2^{-n}$ for
every $u\in\{\pm1\}^n$.
\end{lemma}

\begin{proof}
For adjacent $s\in\cE$
and $y\in\cO$ let $U_{sy}\colon Q_y\mathcal H_\tau\to P_s\mathcal H_\tau$ be
the unitary $\sqrt n\,P_s|_{Q_y\mathcal H_\tau}$ of the proof of
Lemma~\ref{lem:support}(d); its adjoint is
$\sqrt n\,Q_y|_{P_s\mathcal H_\tau}$, and $U_{sy}U_{s'y}^*=nP_sQ_yP_{s'}$ on
$P_{s'}\mathcal H_\tau$ whenever $s$ and $s'$ are both adjacent to $y$.

\emph{Face relations.} Let $s,s',y,y'$ form a square face, with $s,s'\in\cE$
and $y,y'\in\cO$. Since $P_sP_{s'}=0$, $\sum_{y''}Q_{y''}=\Id$, and only common neighbours contribute
by Lemma~\ref{lem:support}(c),
\[
0=nP_s\Bigl(\sum_{y''}Q_{y''}\Bigr)P_{s'}=U_{sy}U_{s'y}^*+U_{sy'}U_{s'y'}^*
\]
on $P_{s'}\mathcal H_\tau$, and in the same way, from $Q_yQ_{y'}=0$,
$U_{sy}^*U_{sy'}+U_{s'y}^*U_{s'y'}=0$ on $Q_{y'}\mathcal H_\tau$. Put
$\tilde U_{sy}\coloneqq\varepsilon_{sy}U_{sy}$. By \eqref{eq:face} these
relations become
\begin{equation}\label{eq:holonomy}
\tilde U_{sy}\tilde U_{s'y}^*=\tilde U_{sy'}\tilde U_{s'y'}^*,\qquad
\tilde U_{sy}^*\tilde U_{sy'}=\tilde U_{s'y}^*\tilde U_{s'y'} .
\end{equation}

\emph{Path independence.} We transport a vector along an edge from $y$ to $s$
by $\tilde U_{sy}$ and
from $s$ to $y$ by $\tilde U_{sy}^*$, and along a path by composition. A path
is a sequence of coordinate flips. Exchanging two consecutive distinct flips
does not change the transport, by the first relation of \eqref{eq:holonomy}
when the path is at an even string before them and by the second when it is
at an odd string; two consecutive flips of the same coordinate cancel, since
$\tilde U_{sy}$ is unitary. A closed path flips every coordinate an even
number of times, so exchanges bring two flips of the same coordinate together
and the second move removes them; repeating this reduces the path to the
empty path, so its transport is the identity. Hence the transport between
two strings does not depend on the path.

\emph{Bases and the identities for $P_s$, $Q_y$ and $\bar B_j$.} Fix a
unitary $V_{s_*}\colon\mathbb C^m\to P_{s_*}\mathcal H_\tau$,
that is, an orthonormal basis of this block,
where $s_*\coloneqq(1,\dots,1)\in\cE$, and let $V_u$ be its transport
to the string $u$. This gives unitaries $V_s\colon\mathbb C^m\to P_s\mathcal H_\tau$
and $V_y\colon\mathbb C^m\to Q_y\mathcal H_\tau$ with $\tilde U_{sy}V_y=V_s$,
that is,
\begin{equation}\label{eq:frames}
V_s^*U_{sy}V_y=\varepsilon_{sy}\Id_m\qquad\text{for adjacent }s,y .
\end{equation}
Define $W\colon\mathbb C^d\otimes\mathbb C^m\to\mathcal H_\tau$ by
$W(\ket s\otimes v)\coloneqq V_sv$. It is unitary because the blocks
$P_s\mathcal H_\tau$ are orthogonal and span $\mathcal H_\tau$, and
$W^*P_sW=P_s^0\otimes\Id_m$. For odd $y$, $Q_y=\sum_{s,s'}P_sQ_yP_{s'}$ with
$s$ and $s'$ adjacent to $y$, and by \eqref{eq:frames}
$P_sQ_yP_{s'}=\frac1nU_{sy}U_{s'y}^*P_{s'}
=\frac1n\varepsilon_{sy}\varepsilon_{s'y}V_sV_{s'}^*$. Hence
\[
W^*Q_yW=\frac1n\sum_{s,s':\,d_H(s,y)=d_H(s',y)=1}\varepsilon_{sy}\varepsilon_{s'y}\ket s\bra{s'}\otimes\Id_m
=Q_y^0\otimes\Id_m .
\]
Consequently $W^*\bar D_jW=D_j^0\otimes\Id_m$ and
$W^*\bar C_jW=C_j^0\otimes\Id_m$, and by Lemma~\ref{lem:support}(b),
$W^*\bar B_jW=(X_j^0/(2\beta_n))\otimes\Id_m=B_j^0\otimes\Id_m$, since $X_j^0$
is real symmetric.

\emph{The generated algebra.} The products
$P_sQ_yP_{s'}=\frac1n\varepsilon_{sy}\varepsilon_{s'y}
W(\ket s\bra{s'}\otimes\Id_m)W^*$, for distinct even $s,s'$ with a common
neighbour $y$, and their products along chains of such steps give every
$W(\ket s\bra{s'}\otimes\Id_m)W^*$, because any two even strings are joined by
a chain of steps that change two coordinates. Together with the $P_s$ they
generate $W(M_d(\mathbb C)\otimes\Id_m)W^*$, and every $P_s$ and $Q_y$ lies in
this algebra.

\emph{The state $\tau$ and the traces.} Since $\tau$ commutes with every $P_s$,
$W^*\tau W=\sum_s\ket s\bra s\otimes\tau_s$ for positive matrices $\tau_s$. Since $\tau$ also commutes
with every $Q_y$, it commutes with $P_sQ_yP_{s'}$, which gives
$\tau_s=\tau_{s'}$ whenever $s$ and $s'$ have a common neighbour, hence for
all even strings. Put $\xi\coloneqq d\,\tau_s$; then
$W^*\tau W=\frac1d\Id_d\otimes\xi$, $\Tr\xi=\Tr\tau=1$, and $\xi$ is positive
definite because $\tau$ is invertible on $\mathcal H_\tau$. Finally
$\Tr\sigma_s=\frac12\Tr(\tau P_s)=\frac1{2d}=2^{-n}$, and likewise for odd
strings.
\end{proof}

Lemmas~\ref{lem:support} and \ref{lem:canonical} determine Bob's side of an
optimal strategy: the support of his reduced state, his conditional states
and his measurements on it. Alice's effects, Eve's purifying system and the
support of Alice's state remain; to reach them we use the shared state itself.
The identities $\sigma_s=\frac12\tau P_s$ and $\sigma_y=\frac12\tau Q_y$ say
that, in each row, Alice's outcome and the outcome of the projective
measurement $(P_s)$, respectively $(Q_y)$, on Bob's side always coincide, and
positivity turns this into relations between Alice's effects and Bob's
projections acting on the purification. These relations make the state of Bob
and Eve commute with Bob's projections, and the algebra statement of
Lemma~\ref{lem:canonical} then gives it a product form, the maximally mixed
state of $\mathbb C^d$ tensored with a state of the ancillary factor and Eve's
system, which places Eve's system in the ancillary factor. Uniqueness of
purifications then produces Alice's isometry.

\begin{proof}[Proof of Theorem~\ref{thm:rigidity}]
Consider a finite-dimensional strategy with winning probability $p_n$ and a
purification $\psi\coloneqq\psi_{ABE}$ of $\rho_{AB}$, and define $\sigma_u$
and $\tau=\rho_B$ as in \eqref{eq:bobstates}, with $B_j=F_{+|j}-F_{-|j}$ as in
\eqref{eq:observables}. The operators $\sigma_u$ are positive and satisfy
\eqref{eq:assemblage}. The $B_j$ are Hermitian contractions and
$\beta=2p_n-1=\beta_n$, so
Lemmas~\ref{lem:support} and \ref{lem:canonical} apply on Bob's occupied
support $\mathcal H_\tau=\supp\rho_B$, with projections $P_s$ and $Q_y$,
multiplicity $m$ and unitary $W$. We regard $P_s$ and $Q_y$ as projections on
$\mathcal H_B$ that vanish on the orthogonal complement of $\mathcal H_\tau$.

\emph{Alice's effects on the state.} Fix $s\in\cE$. By
Lemma~\ref{lem:support}(a),
\begin{gather*}
\langle\psi,(M_{s|0}\otimes(\Id-P_s))\psi\rangle=2\Tr\bigl((\Id-P_s)\sigma_s\bigr)
=\Tr\bigl((\Id-P_s)\tau P_s\bigr)=0,\\
\langle\psi,((\Id-M_{s|0})\otimes P_s)\psi\rangle=\sum_{s'\ne s}2\Tr(P_s\sigma_{s'})
=\sum_{s'\ne s}\Tr(P_s\tau P_{s'})=0 .
\end{gather*}
Both operators are positive, as tensor products of positive operators, so
they annihilate $\psi$: $M_{s|0}(\Id-P_s)\psi=0$ and $(\Id-M_{s|0})P_s\psi=0$,
where each operator acts on its own factor. Subtracting the second relation
from the first gives
\begin{equation}\label{eq:transfer}
M_{s|0}\psi=P_s\psi,\qquad\text{and likewise}\qquad M_{y|1}\psi=Q_y\psi\quad(y\in\cO).
\end{equation}

\emph{The state of Bob and Eve.} Let $\rho_{BE}\coloneqq\Tr_A\ket\psi\bra\psi$.
Taking the partial trace over $A$ of $M_{s|0}\ket\psi\bra\psi=P_s\ket\psi\bra\psi$
and of its adjoint, and using $\Tr_A(M\ket\psi\bra\psi)=\Tr_A(\ket\psi\bra\psi M)$
for operators $M$ on $\mathcal H_A$, we obtain $P_s\rho_{BE}=\rho_{BE}P_s$, and
in the same way $Q_y\rho_{BE}=\rho_{BE}Q_y$. Since $\Tr_E\rho_{BE}=\tau$, the
operator $\rho_{BE}$ is supported in $\mathcal H_\tau\otimes\mathcal H_E$. By
Lemma~\ref{lem:canonical}, $(W^*\otimes\Id_E)\rho_{BE}(W\otimes\Id_E)$
commutes with $M_d(\mathbb C)\otimes\Id_m\otimes\Id_E$, hence equals
$\frac1d\Id_d\otimes\zeta$ for a density operator $\zeta$ on
$\mathbb C^m\otimes\mathcal H_E$.

\emph{Alice's isometry.} Let $r\coloneqq\operatorname{rank}\zeta$, and let
$\ket\eta\in\mathbb C^r\otimes\mathbb C^m\otimes\mathcal H_E$ be a purification
of $\zeta$; its reduced state on $\mathbb C^r$ is positive definite. Then
$\ket{\Phi_d}\otimes\ket\eta$ and $(\Id_A\otimes W^*\otimes\Id_E)\psi$ purify
the same state $\frac1d\Id_d\otimes\zeta$ of Bob and Eve. Alice's occupied
support has dimension $\operatorname{rank}\rho_A=\operatorname{rank}\rho_{BE}=dr$,
which is also the dimension of $\mathbb C^d\otimes\mathbb C^r$. By uniqueness
of purifications there is a unitary $V_A$ from $\supp\rho_A$ onto
$\mathbb C^d\otimes\mathbb C^r$ with
\[
(V_A\otimes W^*\otimes\Id_E)\psi=\ket{\Phi_d}\otimes\ket\eta .
\]

\emph{Alice's effects on her support.} Let $\Pi_A$ be the projection onto
$\supp\rho_A$. The vector $P_s\psi$ lies in
$\supp\rho_A\otimes\mathcal H_B\otimes\mathcal H_E$, so \eqref{eq:transfer}
gives $(\Id-\Pi_A)M_{s|0}\psi=0$. An operator $L$ on $\mathcal H_A$ with
$L\psi=0$ vanishes on $\supp\rho_A$, because $\|L\psi\|^2=\Tr(L^*L\rho_A)$;
hence $(\Id-\Pi_A)M_{s|0}\Pi_A=0$, and $M_{s|0}$, being Hermitian, leaves
$\supp\rho_A$ and its orthogonal complement invariant. On
$\ket{\Phi_d}\otimes\ket\eta$ the operator $P_s^0\otimes\Id_m$ on Bob's side
acts as $(P_s^0)^{\Tp}\otimes\Id_r=P_s^0\otimes\Id_r$ on Alice's side. Hence,
applying $V_A\otimes W^*\otimes\Id_E$ to \eqref{eq:transfer} and using
$W^*P_sW=P_s^0\otimes\Id_m$, we find that the operator
$V_AM_{s|0}V_A^*-P_s^0\otimes\Id_r$ on Alice's side annihilates
$\ket{\Phi_d}\otimes\ket\eta$. The reduced state of this vector on
$\mathbb C^d\otimes\mathbb C^r$ is positive definite, so the operator vanishes
there: $V_AM_{s|0}V_A^*=P_s^0\otimes\Id_r$ on $\mathbb C^d\otimes\mathbb C^r$.
The same argument gives $V_AM_{y|1}V_A^*=Q_y^0\otimes\Id_r$.

\emph{Bob's effects.} By Lemma~\ref{lem:support}(b),
$F_{b|j}=\frac12(\Id+bB_j)$ leaves $\mathcal H_\tau$ invariant, and by
Lemma~\ref{lem:canonical}, $W^*F_{b|j}W=\frac12(\Id+bB_j^0)\otimes\Id_m$ on
it.

\emph{Conclusion.} Extend $V_A$ to an isometry of $\mathcal H_A$ into
$\mathbb C^d\otimes\mathcal H_{A'}$, for a space
$\mathcal H_{A'}\supseteq\mathcal K_A\coloneqq\mathbb C^r$ large enough, by
mapping the orthogonal complement of $\supp\rho_A$ isometrically into
$\mathbb C^d\otimes(\mathcal H_{A'}\ominus\mathcal K_A)$, and extend
$V_B\coloneqq W^*$ from $\mathcal H_\tau$ in the same way, with
$\mathcal K_B\coloneqq\mathbb C^m$. These isometries satisfy
\eqref{eq:extract}, which is (i); they map the occupied supports onto
$\mathbb C^d\otimes\mathcal K_A$ and $\mathbb C^d\otimes\mathcal K_B$, which
with the invariance shown above is (ii); and on these subspaces the effects
take the forms (iii) and (iv). The occupied supports have dimensions $dr$ and
$dm$, which are divisible by $d$, and the reference strategy has local
dimension $d$, which is (v). For (vi), the statistics of a strategy
depend only on its state and on the compressions of its effects to the
occupied supports. For a strategy of the stated form these are the reference
strategy tensored with identities on the ancillary factors, together with the
vector $\ket\eta$, so its winning probability is $p_n$ by
Lemma~\ref{lem:reference}.
\end{proof}

The first two of the four stages of the proof used the strategy only through
Bob's conditional states and his observables.
Alice's two row measurements prepare on Bob's side two ensembles, one indexed
by the even and one by the odd strings, with the same average state $\tau$. A
random access code whose states for the even and for the odd input strings
have the same average supplies such a pair of ensembles directly, and in such a code only the
parity of the full input string need be hidden. Section~\ref{sec:codes} transfers
the value and the classification to these codes.

\section{Optimal codes hiding the full input parity}\label{sec:codes}
Proposition~\ref{prop:elementary} and Lemmas~\ref{lem:support} and
\ref{lem:canonical} concern only positive operators $\sigma_u$ satisfying
\eqref{eq:assemblage} and Bob's observables. For a code that hides the full
input parity, the uniformly weighted encoding states satisfy the same
equations. For three columns, \cite[Proposition~7.1]{EZ} equates the game
and code optima by turning strategies into codes and back. For every $n\ge2$,
the bound and Suzuki's code give the optimum. The equality conditions
determine all optimal encodings and their decoders on the support of the
average state.

Consider normalized states $\rho_u$, $u\in\{\pm1\}^n$, on a common
finite-dimensional Hilbert space $\mathcal H$, and binary decoding POVMs
$(F_{+|j},F_{-|j})$, $j\in[n]$. The input string $u$ is uniformly
distributed, the requested coordinate $j$ is independent of $u$ and uniform
on $[n]$, and the decoder outputs a guess of $u_j$. The average success
probability is
\begin{equation}\label{eq:success}
p\coloneqq\frac1{n2^n}\sum_{u\in\{\pm1\}^n}\sum_{j=1}^n\Tr\bigl(\rho_uF_{u_j|j}\bigr).
\end{equation}
We say that the code hides the full input parity if
\begin{equation}\label{eq:hiding}
\frac1{2^{n-1}}\sum_{s\in\cE}\rho_s=\frac1{2^{n-1}}\sum_{y\in\cO}\rho_y\eqqcolon\tau .
\end{equation}
The definition requires only the parity of the full input string to be
hidden; parities of fewer bits may be revealed. The encoding space has arbitrary finite dimension.

Parity-oblivious encodings were introduced in \cite{SBKTP}. Chailloux,
Kerenidis, Kundu and Sikora consider encodings that hide the parities of all
subsets of odd size at least three, and leave the optimal bounds for them
open \cite[Sec.~1.1, arXiv v1]{CKKS}; their model coincides with
\eqref{eq:hiding} only for $n=3$. For odd $n\ge5$ their constraints include
\eqref{eq:hiding}, and for even $n\ge4$ the full input parity
has even size, so their constraints and \eqref{eq:hiding} concern disjoint
sets of parities. The constrained prepare-and-measure
scenario of Singh, Sasmal, Nautiyal and Pan hides the parity of every set of
at least two bits \cite[Sec.~III]{Singh}, a different feasible set for $n>2$.

Theorem~\ref{thm:codes} determines the largest success probability under
\eqref{eq:hiding} over all finite dimensions. Writing
$B_j\coloneqq F_{+|j}-F_{-|j}$ for the decoding observable, \eqref{eq:success} becomes
\[
p=\frac12+\frac1{n2^{n+1}}\sum_{j=1}^n
\Tr\Bigl[\Bigl(\sum_{s\in\cE}s_j\rho_s+\sum_{y\in\cO}y_j\rho_y\Bigr)B_j\Bigr].
\]
To realize this score in the rectangle game, choose an eigenbasis $\{\ket k\}$
of $\tau$ on its support, with eigenvalues $\lambda_k$, and let the players
share $\sum_k\sqrt{\lambda_k}\ket{k,k}$.
For each row use the outcomes $u$ of its prescribed parity and take Alice's
effect on $\supp\tau$ to be
\[
M_u=2^{1-n}\bigl(\tau^{-1/2}\rho_u\tau^{-1/2}\bigr)^{\Tp},
\]
where the inverse and transpose are taken on the support and in the chosen
basis, respectively. Equation~\eqref{eq:hiding} makes the effects sum to
the identity on each row. Bob's unnormalized state for outcome $u$, conditional
on the row, is $\sqrt{\tau}M_u^{\Tp}\sqrt{\tau}=2^{1-n}\rho_u$.
The row has probability $1/2$, so the joint weight of each input is $2^{-n}$.
Bob's original decoders therefore give the code's success probability in the game.

Roy and Pan study condition~\eqref{eq:hiding} for encodings into $n-1$ qubits
\cite[Sec.~VI, Eqs.~(41)--(42), arXiv v1]{RP}. In their construction the
two signed sums for each middle coordinate $j=2,\dots,n-1$ are
the same operator (their Eq.~(41)). With their decoders they obtain
$1/2+(n-2+\sqrt2)/(2n)$, which they describe as the optimal success
probability (their Eq.~(42)).
Condition~\eqref{eq:hiding} equates only the two parity averages.
In the same dimension $d=2^{n-1}$, Suzuki's encoding states $P_s^0,Q_y^0$
of \eqref{eq:reference} give the common average $\Id_d/d$ and signed sums
$D_j^0,C_j^0$. These sums differ for every $j$, since
$(D_j^0-C_j^0)^2=4\Id_d/n$ by \eqref{eq:construction}.
With the decoders $\frac12(\Id+bB_j^0)$ this code attains
$p_n=1/2+\sqrt{n(n-1)}/(2n)$.
For every $n\ge3$ it therefore gives a counterexample to the bound in
Roy and Pan's Eq.~(42) when applied to all codes on $n-1$ qubits
satisfying \eqref{eq:hiding} alone, since
\[
n(n-1)-(n-2+\sqrt2)^2=(3-2\sqrt2)(n-2)>0 .
\]
For $n=3$ the same comparison is made in \cite[Sec.~7]{EZ}. The upper bound
in the following theorem also follows from \cite[Lemma~1]{TJ}, whose proof
is independent of the dimension, together with the equal parity averages (through the
first inequality in \eqref{eq:hamming}), and
Suzuki's code attains it. Relative to these works the theorem adds the
classification of the optimal codes, whose three-bit case is
\cite[Theorem~7.2]{EZ}.

\begin{theorem}[Optimal codes hiding the full input parity]\label{thm:codes}
Let $n\ge2$ and $d=2^{n-1}$. Let $\rho_u$, $u\in\{\pm1\}^n$, be normalized
states on a finite-dimensional Hilbert space $\mathcal H$ satisfying
\eqref{eq:hiding}, and let $(F_{+|j},F_{-|j})$, $j\in[n]$, be binary POVMs on
$\mathcal H$. Then the success probability \eqref{eq:success} satisfies
$p\le p_n$. If $p=p_n$, there are a Hilbert space $\mathcal K$, a density
operator $\xi$ on $\mathcal K$ and an isometry
$V\colon\mathcal H\to\mathbb C^d\otimes\mathcal K$ such that
\begin{equation}\label{eq:codeform}
V\rho_sV^*=P_s^0\otimes\xi\quad(s\in\cE),\qquad
V\rho_yV^*=Q_y^0\otimes\xi\quad(y\in\cO).
\end{equation}
Moreover $V(\supp\tau)=\mathbb C^d\otimes\supp\xi$, the decoders leave
$\supp\tau$ invariant, and on $V(\supp\tau)$
\[
VF_{b|j}V^*=\tfrac12\bigl(\Id+bB_j^0\bigr)\otimes\Id\qquad(b=\pm1,\ j\in[n]).
\]
Conversely, states of the form \eqref{eq:codeform} satisfy \eqref{eq:hiding}
and attain $p_n$ with any decoders that take this form on $V(\supp\tau)$. In particular $\operatorname{rank}\tau=d\operatorname{rank}\xi$,
and every $\rho_u$ has the same rank as $\xi$.
\end{theorem}

\begin{proof}
We write the code as a family of operators as in
Proposition~\ref{prop:elementary} and apply Lemmas~\ref{lem:support} and
\ref{lem:canonical}. Put $\sigma_u\coloneqq2^{-n}\rho_u$. By
\eqref{eq:hiding}, $\sum_s\sigma_s=\sum_y\sigma_y=\frac12\tau$ and
$\Tr\tau=1$, so \eqref{eq:assemblage} holds. Since
$F_{b|j}=\tfrac12(\Id+bB_j)$,
\[
p=\frac1n\sum_{j=1}^n\sum_u\Tr\Bigl(\sigma_u\frac{\Id+u_jB_j}2\Bigr)
=\frac12+\frac1{2n}\sum_{j=1}^nt_j=\frac{1+\beta}2
\]
with $t_j$ and $\beta$ as in Proposition~\ref{prop:elementary}, which
therefore gives $p\le p_n$.

Suppose $p=p_n$, that is, $\beta=\beta_n$. By Lemmas~\ref{lem:support} and
\ref{lem:canonical}, $\rho_s=2^n\sigma_s=2^{n-1}\tau P_s$, and since
$2^{n-1}=d$,
\[
W^*\rho_sW=d\Bigl(\frac1d\Id_d\otimes\xi\Bigr)\bigl(P_s^0\otimes\Id_m\bigr)=P_s^0\otimes\xi
\]
for even $s$, and likewise $W^*\rho_yW=Q_y^0\otimes\xi$ for odd $y$. By
Lemma~\ref{lem:support}(b) the decoders leave $\mathcal H_\tau=\supp\tau$
invariant, and by Lemma~\ref{lem:canonical},
$W^*F_{b|j}W=\frac12(\Id+bB_j^0)\otimes\Id_m$ on it. Extend $W^*$ to an
isometry $V$ of $\mathcal H$ into $\mathbb C^d\otimes\mathcal K$, with
$\mathcal K\supseteq\mathbb C^m$, by mapping the orthogonal complement of
$\supp\tau$ isometrically into $\mathbb C^d\otimes(\mathcal K\ominus\mathbb C^m)$,
and extend $\xi$ by zero. Every $\rho_u$ is supported in $\supp\tau$, since
$\rho_u\le2^{n-1}\tau$, so the state identities are preserved, and
$V(\supp\tau)=\mathbb C^d\otimes\supp\xi$. The rank statements follow from
the tensor forms. Conversely, states of the form \eqref{eq:codeform} satisfy
\eqref{eq:hiding} because $\sum_sP_s^0=\sum_yQ_y^0=\Id_d$. For the reference
states $P_s^0$ and $Q_y^0$ with the decoders $\frac12(\Id+bB_j^0)$, the operators $2^{-n}\rho_u$ are
Bob's conditional states in the reference strategy (see the paragraph after
Lemma~\ref{lem:reference}), so $p=p_n$ by
Lemma~\ref{lem:reference}. The same score follows for \eqref{eq:codeform}
because $\Tr\xi=1$ and every encoding state is supported on $\supp\tau$.
\end{proof}

\begin{remark}[Approximate hiding]\label{rem:approx}
Drop the condition \eqref{eq:hiding}, let
$\tau_\pm\coloneqq2^{1-n}\sum_{u_1\cdots u_n=\pm1}\rho_u$, and let
$e\coloneqq\frac12\|\tau_+-\tau_-\|_1$ be their trace distance. Then
\[
p\le\frac12\Bigl(1+\sqrt{1-\frac{1-e}n}\Bigr).
\]
Indeed, apply the proof of Proposition~\ref{prop:elementary} with
$\tau\coloneqq\frac12(\tau_++\tau_-)$ and $\sigma_u\coloneqq2^{-n}\rho_u$.
The parity of the measured string $w$ is a guess of the parity of $u$ by a
two-outcome measurement. Since the two parity classes are equally likely, the
guess is correct with probability
$\frac12+\frac12\Tr\bigl((\tau_+-\tau_-)\Pi_+\bigr)\le\frac12(1+e)$, where
$0\le\Pi_+\le\Id$ is the effect of the guess ``even''. Hence $u$ and $w$ have
different parities with probability at least $\frac12(1-e)$, which replaces
the first inequality of \eqref{eq:hamming}; the second inequality does not use
\eqref{eq:hiding}. The bound equals $p_n$ at $e=0$ and $1$ at $e=1$.
For $n=3$ this bound is strictly smaller than the upper bound of
\cite[Proposition~7.3]{EZ} for $0<e<1$.
\end{remark}

By Theorems~\ref{thm:value} and \ref{thm:codes}, for every $n\ge2$ the
optimal success probability of the codes equals the optimal winning
probability of the rectangle, $p_n$; for $n=3$ this is \cite[Proposition~7.1]{EZ}. For $n=3$,
the classification in Theorem~\ref{thm:codes} is \cite[Theorem~7.2]{EZ}, up to the conjugation by
$D_2^0$ described after Lemma~\ref{lem:reference}.
Thus achieving $p_n$ fixes both the encoding and the decoders: one isometry
identifies the encoding states with Suzuki's two bases tensored with a common
ancillary state, and the decoders with his measurements on the support of the
average encoding state.

\section{Conclusion}\label{sec:conclusion}
For every number $n\ge2$ of columns, the two-row magic rectangle has optimal
winning probability $p_n=(1+\sqrt{1-1/n})/2$ for finite-dimensional quantum
strategies, for commuting-operator strategies and in the level $1+AB$
relaxation; together with the elementary case $n=1$, this proves
Conjecture~17 of Adamson and Wallden. For every $n\ge2$, the upper bound
follows from one sum-of-squares identity whose residuals are indexed by subsets
of the columns. As a supplementary check, we verified the identity by computer
for $2\le n\le8$, coefficient by coefficient in exact rational arithmetic. A
second upper
bound for finite-dimensional strategies, obtained from the pretty good
measurement on Bob's side, has equality conditions that determine every
optimal finite-dimensional strategy: up to local isometries and ancillary
systems it consists of $n-1$ Bell pairs, Alice's measurements in Suzuki's two
bases and Bob's measurements of the corresponding $n$ decoding observables, on
the occupied supports. The same equality
conditions classify the optimal finite-dimensional random access codes that
hide the full input parity. Two questions
remain.

\emph{Stability near the optimum.} For $n=2$ the CHSH self-test is robust
\cite{MYS}. Fix $n\ge3$ and consider a finite-dimensional strategy winning
with probability at least $p_n-\delta$. Compare its purified state and the
vectors obtained by applying each individual measurement effect to that
state with the corresponding reference vectors. Can one choose local
isometries and a common ancillary vector as in \eqref{eq:extract} so that every pair of corresponding
vectors differs in Hilbert-space norm by at most $f_n(\delta)$, for a
function $f_n(\delta)\to0$ as $\delta\to0$ uniform over all such strategies?
If so, what is the best asymptotic rate? Remark~\ref{rem:tail} bounds the weight
that the pretty good measurement puts on strings at distance at least two from
Alice's string. The vanishing of this weight is the first equality condition
used in Section~\ref{sec:rigidity}. Steps that require quantitative versions
include the orthogonality of the supports of Bob's conditional states for
strings at distance at least two, the transport of bases along the edges of the
cube and the purification argument. A positive answer would
certify $n-1$ Bell pairs robustly from the winning probability alone.

\emph{Rigidity beyond finite dimensions.} Do optimal commuting-operator
strategies have the structure described in Theorem~\ref{thm:rigidity}? Which
entries of an optimal moment matrix at level $1+AB$ must agree with those of
the reference strategy? The value is the same in these
models, while the argument of Section~\ref{sec:rigidity} uses partial traces
and supports of finite-dimensional reduced states.

\appendix
\section{The moment calculation with outcome projectors}\label{app:npa}
Corollary~\ref{cor:relaxed} applies the identity of Theorem~\ref{thm:sos}
inside a truncated moment matrix. We verify here that its expansion uses only
the constraints available at level $1+AB$. As in \cite[Appendix~A]{EZ}, the
point is that each row is one measurement whose outcomes are the legal
strings, so the reductions of degree two and the parity identities already
hold for the outcome projectors.

Write Alice's formal outcome projectors as $M_{s|0}$, $s\in\cE$, and
$M_{y|1}$, $y\in\cO$, and Bob's as $F_{b|j}$, $b\in\{\pm1\}$, $j\in[n]$. The
elementary relations are
\begin{equation}\label{eq:outcome-relations}
M_{u|x}M_{u'|x}=\delta_{uu'}M_{u|x},\qquad \sum_uM_{u|x}=\Id,\qquad
F_{b|j}F_{b'|j}=\delta_{bb'}F_{b|j},\qquad \sum_bF_{b|j}=\Id,
\end{equation}
with self-adjoint letters, and every letter of Alice commutes with every
letter of Bob.
The $1+AB$ word set is
\[
\mathcal V\coloneqq\{\Id\}\cup\{M_{u|x}\}\cup\{F_{b|j}\}\cup\{M_{u|x}F_{b|j}\}.
\]
A feasible moment matrix has entries $\Gamma_{w_1,w_2}\coloneqq L(w_1^*w_2)$
for $w_1,w_2\in\mathcal V$, given by a linear functional $L$ on words with
$L(\Id)=1$; it is positive semidefinite
and obeys conjugate symmetry and the zero, word-identification and
completeness constraints induced by \eqref{eq:outcome-relations} \cite{NPA}.
After the letters are ordered by player, the domain of $L$ consists of words
with at most two letters of Alice and two of Bob. There are
$1+2^n+2n+n2^{n+1}$ indices in the description with all outcomes, and
$(2^n-1)(n+1)$ after one outcome of each measurement is eliminated by
completeness; for $n=3$ these are the numbers $63$ and $28$ of
\cite[Appendix~A]{EZ}. By completeness, as for \eqref{eq:score}, the winning
probability of a feasible matrix is $\frac12+L(S)/(4n)$, with $S$ written in
the letters as below.

For $T\subseteq[n]$ define the formal combinations
$D_T\coloneqq\sum_ss_TM_{s|0}$ and $C_T\coloneqq\sum_yy_TM_{y|1}$, where
$u_T=\prod_{j\in T}u_j$. Put
$X_T\coloneqq D_T+C_T$, and let $B_j\coloneqq F_{+|j}-F_{-|j}$. Every
$s\in\cE$ has $s_{[n]}=1$ and every $y\in\cO$ has $y_{[n]}=-1$, so
$D_{U^c}=D_U$ and $C_{U^c}=-C_U$ hold as identities between linear
combinations of letters, before any relation is used. Orthogonality and
completeness give the reductions
\begin{equation}\label{eq:quadratic-reductions}
D_UD_V=D_{U\triangle V},\qquad C_UC_V=C_{U\triangle V},\qquad
D_\emptyset=C_\emptyset=B_j^2=\Id ;
\end{equation}
for instance,
$D_UD_V=\sum_{s,s'}s_Us'_VM_{s|0}M_{s'|0}=\sum_ss_Us_VM_{s|0}=D_{U\triangle V}$.
These reductions remain valid inside moments with up to two letters of the
other player, which covers every context in the expansion. Representative
constraints are
\begin{align*}
L(M_{u|x}M_{u'|x}F_{b|j}F_{b'|k})&=\delta_{uu'}L(M_{u|x}F_{b|j}F_{b'|k}),\\
L(M_{u|x}M_{u'|x'}F_{b|j}F_{b'|j})&=\delta_{bb'}L(M_{u|x}M_{u'|x'}F_{b|j}).
\end{align*}
In the first equality the left and right sides are the entries
$\Gamma_{M_{u|x}F_{b|j},\,M_{u'|x}F_{b'|k}}$ and
$\Gamma_{F_{b|j},\,M_{u|x}F_{b'|k}}$; in the second, the right side is the
entry $\Gamma_{M_{u|x},\,M_{u'|x'}F_{b|j}}$. Completeness in these contexts is
likewise a relation among entries of the same matrix.

Each residual of Theorem~\ref{thm:sos} belongs to $\operatorname{span}\mathcal V$:
$X_T$ is a combination of Alice's projectors, and $X_TB_j$ is a combination
of products of one projector of Alice and one of Bob. In the formal residuals
take $X_\emptyset=2\Id$ and $X_{[n]}=0$ before squaring. In the terms linear in
Bob's reflections, the two boundary anticommutators are therefore
$\ac{X_j}{2\Id}=4X_j$ and $\ac{X_{[n]\setminus\{j\}}}{0}=0$. In the proof of
Theorem~\ref{thm:sos}, the products of an operator of row $0$ with one of
row $1$ cancel without being reduced, between complementary subsets or, on
each edge between nonempty proper subsets, between the terms from its two vertices,
and every other step is one of the reductions \eqref{eq:quadratic-reductions},
applied with at most two letters of Bob as context, or a commutation of
letters of different players. Thus every step stays in the domain of $L$, and
applying $L$ to \eqref{eq:sos} gives
\[
2\beta_ng_n\bigl(2n\beta_n-L(S)\bigr)
=\sum_T\mu_{|T|}L(R_T^*R_T)+h_n\bigl(L(R_\emptyset^*R_\emptyset)+L(R_{[n]}^*R_{[n]})\bigr)\ge0 .
\]
Each term on the right is the quadratic form of $\Gamma$ evaluated at the
coefficient vector of a residual, hence nonnegative because $\Gamma$ is
positive semidefinite. This proves $\omega_{1+AB}(2,n)\le p_n$. The moment
matrix of the reference strategy is feasible and attains equality.

\section{Projective dilation of commuting-operator strategies}\label{app:dilation}
Corollary~\ref{cor:relaxed} applies Theorem~\ref{thm:sos}, which concerns
reflections, to commuting-operator strategies with general measurements. The
reduction to projective measurements is standard \cite[Sec.~2.2]{NPA}; we
write out the construction because it must keep the measurements of different
players commuting.

\begin{lemma}[Projective dilation]\label{lem:dilation}
Let $\psi$ be a unit vector in a Hilbert space $\mathcal H$, and let
$(M_{u|x})_u$ for $x\in\{0,1\}$ and $(F_{b|j})_b$ for $j\in[n]$ be POVMs on
$\mathcal H$ with finitely many outcomes such that
$M_{u|x}F_{b|j}=F_{b|j}M_{u|x}$ for all indices. There are a Hilbert space
$\widetilde{\mathcal H}$, an isometry $J\colon\mathcal H\to\widetilde{\mathcal H}$
and projective measurements $(\widetilde M_{u|x})_u$ and
$(\widetilde F_{b|j})_b$ on $\widetilde{\mathcal H}$, with the same outcome
sets, such that every $\widetilde M_{u|x}$ commutes with every
$\widetilde F_{b|j}$ and
\[
\langle J\psi,\widetilde M_{u|x}\widetilde F_{b|j}J\psi\rangle
=\langle\psi,M_{u|x}F_{b|j}\psi\rangle\qquad\text{for all }u,x,b,j.
\]
\end{lemma}

\begin{proof}
We dilate each measurement on its own ancillary system and check that the
dilations of different players still commute. Consider first one POVM
$(E_a)_{a=1}^k$ on $\mathcal H$. The map
$V\colon h\mapsto\sum_a\sqrt{E_a}h\otimes\ket a$ is an isometry of
$\mathcal H$ into $\mathcal H\otimes\mathbb C^k$. On
$\mathcal H\otimes\mathbb C^{k+1}$, with ancillary basis
$\ket0,\ket1,\dots,\ket k$, let $U$ have the operator entries
\[
U_{00}\coloneqq0,\qquad U_{a0}=U_{0a}\coloneqq\sqrt{E_a},\qquad
U_{ab}\coloneqq\delta_{ab}\Id-\sqrt{E_a}\sqrt{E_b}\qquad(1\le a,b\le k),
\]
that is, the blocks $0$, $V^*$, $V$ and $\Id-VV^*$. Since $V^*V=\Id$, the
operator $U$ is Hermitian with $U^2=\Id$. Put
\[
\Pi_a\coloneqq U\bigl(\Id\otimes\ket a\bra a+\delta_{a1}\Id\otimes\ket0\bra0\bigr)U ,
\]
a projective measurement in which the initial ancillary state $\ket0$ is
assigned to the outcome $1$. Since $U(h\otimes\ket0)=Vh$, the compression of
$\Pi_a$ to $\mathcal H\otimes\ket0$ is $V^*(\Id\otimes\ket a\bra a)V=E_a$.
Every operator entry of $U$ and of $\Pi_a$ lies in the norm-closed algebra
generated by $\Id,E_1,\dots,E_k$, since each $\sqrt{E_a}$ is a norm limit of
polynomials in $E_a$; hence these entries commute with every operator that
commutes with all the $E_a$.

Now attach to $\mathcal H$ one ancillary system for each of Alice's two
inputs and one for each of Bob's $n$ inputs, of the sizes required above, let
$\widetilde{\mathcal H}$ be the tensor product, and let $J$ embed
$\mathcal H$ with all ancillas in the state $\ket0$. Let $\widetilde M_{u|x}$
be the projections constructed above from $(M_{u|x})_u$ on $\mathcal H$ and
the ancilla of input $x$, acting as the identity on the other ancillas, and
define $\widetilde F_{b|j}$ in the same way. An operator entry of
$\widetilde M_{u|x}$ lies in the algebra generated by Alice's effects of input
$x$; by the commutation property above, applied first to Bob's measurement
and then to Alice's, it commutes with every operator entry of
$\widetilde F_{b|j}$, while the ancillary parts act on different factors. Hence $\widetilde
M_{u|x}$ and $\widetilde F_{b|j}$ commute. Finally, in
$\langle J\psi,\widetilde M_{u|x}\widetilde F_{b|j}J\psi\rangle$ only the
operator entries between the ancillary states $\ket0$ contribute, and these
are $M_{u|x}$ and $F_{b|j}$, which gives the claimed equality.
\end{proof}

\pdfbookmark[1]{References}{references}

\end{document}